\documentclass{aa}  
\usepackage{graphicx}
\usepackage{txfonts}
\usepackage{lipsum}
\usepackage{subcaption}         
                               
\usepackage{lscape}             
                                
\usepackage{placeins}           
                                
\usepackage{xcolor}

\usepackage{natbib}
\bibpunct{(}{)}{;}{a}{}{,} 

\usepackage[colorlinks=true,
            citecolor=blue,
            linkcolor=magenta,
            urlcolor=magenta]{hyperref}

\begin{document}

   \title{Revisiting the protoplanet candidates in MWC 758}

   \subtitle{A panchromatic view of the system with high-contrast imaging from LBT}

\author{
  M.~C.~Vega-Pallauta\inst{1,2} \and
  D.~Mesa\inst{3} \and
  S.~Antoniucci\inst{4} \and
  C.~Desgrange\inst{5} \and
  G.~Li~Causi\inst{4} \and
  V.~D'Orazi\inst{6,4} \and
  G.~Chauvin\inst{1,7} \and
  F.~Pedichini\inst{4} \and
  R.~M.~Anche\inst{8} \and
  D.~Barbato\inst{3} \and
  M.~Bergomi\inst{3} \and
  E.~Carolo\inst{3} \and
  J.~Carlson\inst{8} \and
  S.~Di~Filippo\inst{3} \and
  M.~Dima\inst{3} \and
  S.~Ertel\inst{8,9} \and
  F.~D'Alessio\inst{4} \and
  D.~Fasano\inst{4} \and
  J.~Farinato\inst{3} \and
  T.~Gomes~Machado\inst{3} \and
  D.~Greggio\inst{3} \and
  Th.~Henning\inst{1} \and
  J.~Hom\inst{8} \and
  F.~Laudisio\inst{3} \and
  C.~Lazzoni\inst{3} \and
  J.~Leisenring\inst{8} \and
  L.~Lessio\inst{3} \and
  A.~Lorenzetto\inst{3} \and
  L.~Marafatto\inst{3} \and
  E.~Marini\inst{4} \and
  L.~Merli\inst{3} \and
  L.~Mohr\inst{1} \and
  M.~Montoya\inst{8} \and
  J.~Patience\inst{8} \and
  R.~Piazzesi\inst{4} \and
  J.~Power\inst{9} \and
  D.~Ricci\inst{3} \and
  V.~Testa\inst{4} \and
  G.~Umbriaco\inst{10,11} \and
  P.~Vaccari\inst{4} \and
  D.~Vassallo\inst{3} \and
  V.~Viotto\inst{3} \and
  K.~Wagner\inst{9}
}

\institute{
  Max-Planck-Institut f{\"u}r Astronomie, K{\"o}nigstuhl 17, 69117 Heidelberg, Germany
  \and
  Fakult{\"a}t f{\"u}r Physik und Astronomie, Universit{\"a}t Heidelberg, Im Neuenheimer Feld 226, 69120 Heidelberg, Germany
  \and
  INAF Osservatorio Astronomico di Padova, Vicolo dell’Osservatorio 5, 35122 Padova, Italy
  \and
  INAF Osservatorio Astronomico di Roma, Via Frascati 33, Monte Porzio Catone, Italy
  \and
  European Southern Observatory, Alonso de Córdova 3107 Vitacura, Santiago, Chile
  \and
  Dipartimento di Fisica, Università di Roma Tor Vergata, Via della Ricerca Scientifica 1, 00133 Roma, Italy
  \and
  Laboratoire J.-L. Lagrange, Université Côte d’Azur, CNRS, Observatoire de la Côte d’Azur, 06304 Nice, France
  \and
  Department of Astronomy and Steward Observatory, University of Arizona, 933 N. Cherry Ave. Tucson, AZ 85721-0065, USA
  \and
  Large Binocular Telescope Observatory, University of Arizona, 933 N. Cherry Ave. Tucson, AZ 85721-0065, USA
  \and
  Dipartimento di Fisica e Astronomia “Augusto Righi”, Alma Mater Studiorum – Università di Bologna, Via Piero Gobetti 93/2, 40129 Bologna, Italy
  \and
  INAF Osservatorio di Astrofisica e Scienza dello Spazio di Bologna, Via Piero Gobetti 93/3, 40129 Bologna, Italy 
}

   \date{Received 10 June 2026 / Accepted 28 October 2026}

  \abstract
  {Structures in protoplanetary discs can be the result of interactions between one or more forming planets and the disc, making them natural laboratories to test planet formation theories. The Herbig Ae star MWC~758 in the Taurus star-forming region hosts a protoplanetary disc with a double-spiral structure that has been hypothesised to have been induced by one or more companions.
  With this work, we aim to provide a comprehensive view of the disc across optical, near-infrared, and mid-infrared wavelengths and to confirm two companion candidates in the MWC~758 system reported in the literature. By comparing our detection limits with those from both previous detections and non-detections, we sought to reconcile the conflicting evidence and provide constraints on the masses and accretion rates of these protoplanet candidates.
  We present high-contrast imaging observations obtained with three instruments at the Large Binocular Telescope (LBT), SHARK-VIS (H$\alpha$, 0.6563\,$\mu$m), SHARK-NIR ($H$~band, 1.65\,$\mu$m), and LMIRCam ($L'$~band, 3.8\,$\mu$m), in order to search for accretion signatures and thermal emission from potential companions.
  Our observations resolved the disc's spiral arms and substructures, but we did not detect any point-like sources at the locations of previously detected planetary companion candidates. Our H$\alpha$ observations provide the deepest accretion luminosity limits to date for this system, and we show that a 5\,M$_{\rm{Jup}}$ protoplanet outside the spiral arms would only be detectable if accreting at ${\dot{M}}\geq10^{-8}\,\rm{M_{Jup}\,yr^{-1}}$, assuming that the levels of extinction and variability are negligible. Using evolutionary models, we found that a planetary-mass companion cannot produce the observed $L'$-band magnitude of the point-like source previously detected within the spiral arms. Our results disfavour the previously proposed protoplanet candidate MWC~758~b within the spiral arms, and our non-detection is consistent with MWC~758~c being a planetary-mass object outside the spiral arms.}


   \maketitle
   \nolinenumbers

\section{Introduction}
\label{sec:intro}

Protoplanetary discs, the birthplaces of planets, are commonly found around young stars, as evidenced by infrared and millimetre excess emission in the spectral energy distributions (SEDs) of most pre- and main-sequence stars (e.g. \citealt{CHEN_2016, Contardo_2024}). These discs typically have a lifetime of approximately 10\,Myr, during which most of the gas is accreted onto the central star \citep{Williams_Cieza_2011}. This timescale sets a first constraint on planet formation, with current results suggesting that planets might take 5--10\,Myr to form \citep{Pfalzner_2022}. As planets form and evolve within these discs, they perturb the surrounding gas and dust, generating structures such as spiral arms, gaps, cavities, and asymmetries (e.g. dust traps and dust clumps). These features serve as indirect tracers of ongoing planet formation, potentially providing hints of the location and mass of yet-undetected embedded companions \citep{Pinte_2023}. 

Because of the broad radial temperature profile in protoplanetary discs (from $T_{\rm{in}} \sim 1000$\,K in the innermost regions down to $T_{\rm{out}} \sim 100$\,K in the outer part of the disc, \citealt{Dullemond_2010, Flock_2016}), they can be observed from optical to millimetre wavelengths (e.g. \citealt{Dong_2012a}). Different wavelengths probe different disc regions and dust grain sizes. In the visible and near-infrared, scattered light from micron-sized dust grains dominates the emission and traces the disc surface layers and the spatial distribution of small solids \citep{Benisty_2023, Bae_2023}.

Resolving disc features requires high angular resolution. This has become possible with the development of high-contrast imaging and adaptive optics systems, which are currently capable of probing spatial scales down to $\sim$100\,mas. State-of-the-art direct imaging instruments at 8\,m-class telescopes such as SHARK-NIR \citep{Farinato_2022}, SHARK-VIS \citep{Pedichini_2024}, LMIRCam \citep{Skrutskie_2010, Leisenring_2012, Hinz_2016, Ertel_2020}, GPI \citep{Macintosh_2014}, CHARIS \citep{Groff_2015}, and SPHERE \citep{Beuzit_2019} have revealed a growing number of discs with diverse scattered-light morphologies (e.g. \citealt{Esposito_2020, Rich_2022, Benisty_2023, Engler_2025}).

Despite the large number of detections of disc substructures, direct detections of embedded protoplanets remain rare. To date, protoplanets have been unambiguously detected only within disc cavities or gaps and in only two systems: PDS~70 \citep{Keppler_2018, Haffert_2019} and WISPIT~2 \citep{vanCapelleveen_2025, Close_2025, Lawlor_2026}. In contrast, companion detections in discs with spiral structures have been challenging to confirm. Targeted searches of discs with indirect evidence of hosting a perturber (e.g. proper motion anomalies or non-Keplerian kinematics) have not returned confirmed detections. The scarcity of confirmed protoplanets is commonly attributed to limited contrast, particularly at small separations \citep{Ragusa_2025}, and extinction from circumstellar and circumplanetary disc material \citep{Cugno_2025}. The confirmation of some candidates requires further evidence (e.g. HD~169142, \citealt{Ligi_2018, Gratton_2019, Hammond_2023, Lucas_2025}; HD~135344B, \citealt{Maio_2025}; Elias~24, \citealt{Jorquera_2021}; MWC~758, \citealt{Wagner_2023}), while others have been more directly debated (e.g. AB~Aur, \citealt{Currie_2022, Zhou_2023}).  

Among these candidates, MWC~758 (HD~36112, HIP~25793) presents multiple lines of evidence of embedded companions. MWC~758 is an A8V Herbig star located in the Taurus star-forming region at a distance of $155.9 \pm 0.8$\,pc \citep[from its \textit{Gaia} parallax;][]{Gaiacollab} with an estimated stellar mass of 1.5--1.9\,$\rm{M_\odot}$ \citep{Garufi_2018, Vioque_2018, Izquierdo_2025}. The age of MWC~758 is uncertain. \citet{Meeus_2012} derived an age of $3.5 \pm 2.0$\,Myr from SED and isochrone fitting, a value consistent with the typical $\sim$10\,Myr lifetime of primordial gas-rich protoplanetary discs \citep{Williams_Cieza_2011}. However, more recent studies using improved \textit{Gaia} photometry estimate that MWC~758 is older. Using isochrone fitting combined with \textit{Gaia} DR2 parallaxes, \citet{Vioque_2018} estimated an age of $\sim$8\,Myr. Using \textit{Gaia} DR3 data, \citet{Luhman_2023} classified MWC~758 as a candidate member of the HD~35187 association, with an estimated age of $\sim$18\,Myr. \citet{Garufi_2024} similarly derived an age of 13--14\,Myr, which is broadly consistent with HD~35187 membership. Part of this discrepancy arises from the different assumptions adopted by each study (e.g. stellar parameters, extinction, metallicity). Although more recent studies tend to favour older ages for the system, in this work we adopt the age from \citet{Meeus_2012}. This choice was made in order to compare our results with those of \citet{Reggiani_2018} and \citet{Wagner_2023}, who adopted the same age. We discuss the impact of this assumption on our derived companion mass limits in Sect.~\ref{sec:companion properties}.

The structure of the MWC~758 protoplanetary disc exhibits two prominent spiral arms as well as other structures and substructures near the spirals observed in scattered and polarised light \citep{Benisty2015, Boccaletti2021}. The disc also features an eccentric cavity with a radius of $\sim$50\,au revealed in sub-millimetre observations \citep{Andrews_2011, Dong_2018}. The origin of these structures (either from gravitational instability or planetary perturbations) has been debated. On the one hand, recent kinematic analyses suggest that the proper motions and the deviation from the Keplerian motion of clumps in the disc are not consistent with dust-trapping vortices and are unlikely to be produced by a planetary perturber \citep{Kuo_2024}. 
On the other hand, the disc mass appears insufficient to trigger gravitational instability \citep{Andrews_2011}, and the pattern speeds of the spirals are not consistent with a gravitational instability origin \citep{Ren_2020}. Hydrodynamical simulations further support the planetary perturbation interpretation. In particular, \citet{Baruteau_2019} proposed a two-planet configuration consisting of a $\sim$1.5\,M$_{\rm{Jup}}$ planet at $\sim$35\,au and a $\sim$5\,M$_{\rm{Jup}}$ planet at $\sim$140\,au capable of reproducing the observed spiral morphology, eccentric cavity, and large-scale dust asymmetries. Alternatively, \citet{Calcino_2020} showed that a single $\sim$10\,M$_{\rm{Jup}}$ companion on an eccentric orbit interior to the spiral arms can reproduce the same features without requiring an external perturber.
Dynamical studies of the disc's spirals favour a perturber on a Keplerian orbit at a separation of $\rho = 0.59$\,arcsec \citep[$s = 89$\,au;][]{Ren_2018} or $\rho = 1.1$\,arcsec \citep[$s = 172$\,au;][]{Ren_2020}. Using ALMA, \citet{Zagaria_2025} reported a tentative detection of sulfur monoxide (SO) emission within the disc cavity, which could arise from shocks induced by a companion, by the spiral arms themselves, or by infalling material from the surrounding environment. More recently, the exoALMA programme revealed the complex gas kinematics of this system \citep{Izquierdo_2025} along with dust substructures and asymmetries \citep{Curone_2025} and evidence of a large-scale disc warp \citep{Winter_2025}.
MWC~758 has been the subject of several imaging searches for the inferred embedded companions. \citet{Reggiani_2018} reported a point-like source detected in the $L'$~band inside the spiral arms at a projected separation of $\sim$20\,au (0.11\,arcsec) and with a contrast of $\Delta L' = 7$\,mag at a signal-to-noise ratio (S/N) of $\sim$5 (referred to as `MWC~758~b' hereafter). The non-detection of a fully depleted cavity in micrometre-size dust suggests that this companion candidate should be less massive than 5.5\,$\rm{M_{Jup}}$ \citep{Pinilla_2015, Reggiani_2018}. Subsequent observations in similar wavelengths did not recover this source \citep{Wagner_2019, Wagner_2023}. At larger separations, \citet{Wagner_2019} detected a point-like feature near the southern spiral arm at $s \sim 100$\,au (0.6\,arcsec) in $L'$ and $M'$ band observations obtained with LMIRCam at the Large Binocular Telescope (LBT). The candidate was found to have a contrast of $\Delta L' = 12.5$\,mag (referred to as `MWC~758~c' hereafter). Later, \citet{Wagner_2023} recovered it between 3.8 and 4.14\,$\mu$m using the LBT/ALES integral field spectrograph. The mass ratio of the disc relative to the central star ($q\geq0.005$) suggests a $\geq8\,\rm{M_{Jup}}$ companion, assuming a central star of 1.5–1.9$\rm{M_\odot}$ \citep{Fung_2015}; however, the photometry of MWC~758~c is consistent with a 2--5\,$\rm M_{Jup}$ protoplanet \citep{Wagner_2023}. This candidate has not been unambiguously confirmed, and other deep near-infrared observations have resulted in non-detections. \citet{Boccaletti2021} conducted deep imaging with SPHERE in two observing configurations: IRDIFS\_EXT with the InfraRed Dual-band Imager and Spectrograph (IRDIS) in $K1K2$ (2.110, 2.251\,$\mu$m) and the Integral Field Spectrograph (IFS) in $YH$ (0.95--1.55\,$\mu$m), and IRDIFS with IRDIS in $H2H3$ (1.593, 1.667\,$\mu$m) and IFS in $YJ$ (0.95--1.35\,$\mu$m). Reference differential imaging (RDI) was applied to reduce angular differential imaging (ADI) self-subtraction, but the candidates were not recovered. \citet{Wagner_2024} observed the system with JWST/NIRCam in the F187N, F200W, F405N, and F410M filters with the same result. The non-detection of MWC~758~c at near-IR wavelengths is consistent with the results of \citet{Wagner_2023}, given the red nature of the companion. The non-detection at mid-IR wavelengths is attributed to the shallower sensitivity of the observations at separations below 1\,arcsec, compared to the LBT/ALES observations \citep{Wagner_2023}. 
The system has also been observed in H$\alpha$ in order to search for accretion signatures from forming planets \citep{Huelamo_2018, Cugno_2019, Zurlo_2020}, but no detections have been reported.  

In addition, recent astrometric analyses based on \textit{Gaia} proper motion anomalies suggest the possible presence of a massive (0.18 M$_\odot$) companion with a semi-major axis of $a = 5.8$\,au \citep{Vioque_2026}. However, such a companion would not account for the absence of a fully depleted cavity and is inconsistent with current direct imaging constraints \citep{Pinilla_2015, Reggiani_2018}. Combining calibrated \textit{Hipparcos} and \textit{Gaia} absolute astrometry data, \citet{Blakely_2026} found supporting evidence of a likely sub-stellar companion between 10 and 29\,$\rm{M_{Jup}}$ at $s \sim 20$\,au. Despite extensive observational efforts, the number, locations, and masses of potential companions in the MWC~758 system remain unknown.

In this work, we present a multi-wavelength high-contrast imaging study of the MWC~758 protoplanetary disc. We combined optical, near-, and mid-infrared high-contrast coronagraphic observations obtained with SHARK-VIS, SHARK-NIR, and LMIRCam at the LBT at $\lambda_c =$ 0.6563, 1.65, and 3.8\,$\mu$m, respectively. We describe the observations and data reduction for each instrument in Sect.~\ref{sec: Observations and data reduction}. In Sect.~\ref{sec:Results}, we present our resulting images and detection limits of our observations. Using them, we constrained the physical properties of each companion candidate in the MWC~758 system. In Sect.~\ref{sec:Discussion}, we discuss the consistency between existing evidence supporting planetary or sub-stellar companions, the observed disc structures, point-like sources, and detection limits. Finally, we summarise our conclusions in Sect.~\ref{sec:Conclusions}.

\section{Observations and data reduction}
\label{sec: Observations and data reduction}

\begin{table*}[t!]
\caption{Observations used in this work.}
\label{tab:obs}
\centering
\begin{tabular}{lcccccccc}
\hline
\hline
Target & Obs. date & Instrument & Filter & Coronagraph & FoV rotation & DIT & Total exp. & Seeing \\ 
       &           &            &        &             & (deg)      & (s) & time (s)   & (arcsec) \\ \hline 
       
MWC~758&20 October 2023 & SHARK-VIS  & H$\alpha$ & ...        & 127          & 1   & 10719 & 0.7 \\
MWC~758&25 October 2023 & SHARK-NIR  & $H$ band & Gaussian Lyot & 43         & 29.42 & 2648 & 1.2 \\
HD~45063&25 October 2023 & SHARK-NIR  & $H$ band & Gaussian Lyot & ...         & 29.42 & 883 & ... \\
MWC~758&25 October 2023 & LMIRCam    & $L'$ band & ...           & 124          & 0.89 & 8824 & 1.2 \\ 
HD~45063&25 October 2023 & LMIRCam   & $L'$ band & ...           &  ...           & 0.89 & 2648 & ... \\\hline
\end{tabular}
\tablefoot{HD 45063 was the reference star used for the post-processing of the MWC~758 data.}
\end{table*}

We observed MWC~758 as part of the SHARK-NIR's early science verification phase \citep{Barbato_2024}. We aimed to search for the two previously reported companion candidates MWC~758~b and c (or any other point-like sources), and to investigate the morphology of the disc structures at different wavelengths. A summary of the observations is provided in Table~\ref{tab:obs}. We describe the acquisition and data reduction procedures for each instrument below.

\subsection{SHARK-VIS}
\label{SV reduction}

We observed MWC~758 with SHARK-VIS at the LBT on UT 20 October 2023 using the prismatron dual-band splitter, which provides simultaneous imaging in two narrow-band H$\alpha$ filters, both centred at 656.3\,nm, with a 1\,nm and 10\,nm bandwidth, respectively. The second is used as a `continuum' channel for spectral differential imaging (SDI). Our continuum observation suffered from higher noise due to the central star having a strong H$\alpha$ emission. This raised the H$\alpha$ to continuum flux ratio above the 1:10 bandwidth ratio assumed by the prismatron beam splitter. Hence, we did not use it for our final results.
The field stop was 2.4\,arcsec diameter and plate scale of 6.495\,mas/px. We acquired 10\,719 raw frames with a detector integration time (DIT) of 1\,s, in a $512 \times 512$\,pixel format, for a total exposure time of $\sim3$\,h, covering a field rotation of 127\,deg in pupil-stabilised mode.
The source was observed around the culmination to maximise the field rotation for the application of the ADI technique \citep{Marois2006}. The atmospheric conditions were fairly stable in the last three quarters of the observation, with a median seeing of around 0.7\,arcsec.

SHARK-VIS raw frames were acquired by an ANDOR Zyla 4.2 plus sCMOS science camera. We processed them with the custom \texttt{DReAMS}\footnote{The \texttt{DReAMS} pipeline is not currently publicly available.} (Data Reduction, Analysis, and Modelling for SHARK-VIS) pipeline that our group has developed in-house. 
Initially, we cleaned the frames for detector signatures by performing the following operations:
i) Subtraction of a cleaned average dark image, separately acquired at the end of the observing night;
ii) Correction of a frame-by-frame variable bias pattern, measured on each frame using the column and row averages of pixels outside the field stop;
iii) Masking of cosmic rays; and 
iv) Division by a flat-field map.
We then performed a peak analysis of the cleaned frames via a Gaussian fit to identify and reject all the frames with poor peak quality, based on peak photometry, full width at half maximum (FWHM), and ellipticity.
The selected frames were then co-aligned, via bilinear interpolation, on the basis of the measured peak locations.
Finally, we searched for possible frames with anomalous peak shape (e.g. double-peaked or motion-blurred), using a map of the index of maximum frame per pixel, and removed them. 
After this cleaning, we ended up with 7\,868 selected frames (73.4\% of the raw ones), for a total of about 131\,minutes of exposure time.
The quality of the peak in the H$\alpha$ averaged images was good, with a FWHM of 34 mas (5.23\, pixels), corresponding to an average Strehl ratio of 15.2\%.

We then proceeded to compute the ADI with principal component analysis (PCA-ADI, \citealt{Amara_2012, Soummer_2012}) to subtract the point spread function (PSF) of the central star.
All frames were first cropped to a $400 \times 400$\,pixel size ($\sim2.6\times2.6$\,arcsec) to reduce computation time. 
We tested principal component (PC) values of 20, 50, 100, and 200 to model the PSF in order to subtract it in the ADI process. The best result was obtained using 100 PCs, which maximised the S/N of synthetic planets injected at the same radius as the candidate MWC~758~c.

We also performed a custom PCA-based iterative ADI (PCA-IADI, \citealt{Stapper_2022}). In this approach, the recovered structures from each ADI pass are subtracted from the original frames in order to compute a PSF model that is not affected by the circumstellar structures, thus avoiding ADI attenuation and self-subtraction.
We used a zero threshold in the PCA-IADI, meaning that after each ADI iteration, all positive pixels are used as true object model for the next iteration. We increased the number of PCs by one at each iteration, starting from the first component, over 100 iterations. The final averaged image, depicted in the top-left panel of Fig.~\ref{fig:MWC758results}, is mostly free from self-subtraction artefacts and residual speckle noise. We multiplied the resulting image by a map of the squared distance from the star, also considering the known disc inclination of $21\deg$ and semi-major position angle of $62\deg$ \citep{Isella_2010} to normalise for the $r^{-2}$ decay in disc illumination.

\subsection{SHARK-NIR}
We observed MWC~758 with SHARK-NIR on UT 25 October 2023 in the $H$~band (centred at 1.65\,$\mu$m with a bandwidth of 0.22\,$\mu$m) using the Gaussian Lyot coronagraph in pupil-stabilised mode. We acquired 90 science frames with an exposure time of 29.4\,s per frame, corresponding to a total integration time of $\sim$~45 minutes and a field rotation of 43.3\,deg. The seeing varied between 0.9 and 2.3\,arcsec, with a mean value of 1.2\,arcsec.
Following the observations of MWC~758, a reference star (HD~45063, $H = 8.2$\,mag) was observed to enable the RDI technique. HD~45063 was chosen mainly because it transited approximately one hour later at a similar altitude in the sky. For the reference star, 30 exposures were taken with the same exposure time as for the science target. Atmospheric conditions were not independently measured for the reference-star exposures. As the seeing was highly variable, the reference star may not have been observed under the same conditions as MWC~758, which could affect the quality of the RDI subtraction.

The dataset was reduced using the SHARK pipeline \texttt{sharp}\footnote{The \texttt{sharp} pipeline is not publicly available.}, an in-house built pipeline written in Python, developed specifically to reduce the SHARK-NIR data. This pipeline applies dark subtraction, bad pixel correction, flat field correction, flux normalisation, frame centring, and stacking of the coronagraphic images. 

During the observing sequence, a subset of frames was affected by detector saturation because the star was not properly centred behind the coronagraph. This misalignment was mainly due to unfavourable atmospheric conditions, such as strong winds and poor seeing. These frames were removed before processing the dataset. Frame rejection was based on the measurement of cross-correlation between individual frames and a reference frame using the \texttt{cube\_detect\_badfr\_correlation} function from the Vortex Image Processing (\texttt{VIP}) package \citep{GomezGonzalez_2017, Christiaens_2023}. The reference frame was defined as the median of the cube, and we used the Pearson correlation coefficient as the correlation metric. Frames with correlation coefficients below a threshold of 0.94 were considered outliers and rejected. In total, 21 frames were discarded. We ended up with 69 selected frames (76.7\% of the raw ones), for a total of about 34 minutes of exposure time.

We applied different combinations of ADI, RDI, and PCA for PSF subtraction using the \texttt{VIP} package.
First, we applied PCA-ADI with a varying number of PCs (2, 5, 10, 20, and 50) to search for point-like sources (Fig. \ref{fig:MWC758results}, bottom-middle panel). Algorithms leveraging the ADI strategy tend to over-subtract extended sources, and they are less effective with smaller field of view rotations. To better recover the disc features, instead of applying the classical ADI method, we applied the noADI technique, first applying a Gaussian highpass filtering to the individual frames to enhance structures and features, then derotating and median-combining to produce the final image. To improve the PSF subtraction, we also performed PCA-RDI, PCA-IADI and a PCA-based iterative RDI (PCA-IRDI). The reference PSF and quasi-static speckle patterns were modelled using five PCs for both PCA-ADI and PCA-RDI reductions. For PCA-IADI and PCA-IRDI we used two PCs.
Finally, we applied the data imputation method as described by \citet{Ren_2023}. An anchor matrix was defined to isolate the speckle-dominated region using an annular mask with an inner radius of 35 pixels (0.5 arcsec) and an outer radius of 70 pixels (1.0 arcsec). A boat matrix was constructed using a circular mask that excluded both the SHARK-NIR inner working angle (IWA, $\sim$120\,mas in $H$~band, corresponding to a 9-pixel diameter mask) and the regions outside the spiral arms. This approach provided the best recovery of disc structures. The best image obtained with the SHARK-NIR data for disc recovery is shown in the top-middle panel of Fig.~\ref{fig:MWC758results}.

\subsection{LMIRCam}
Simultaneously with SHARK-NIR, we observed MWC~758 with LMIRCam in the $L'$~band (centred at 3.8\,$\mu$m), this time without a coronagraph, in pupil-stabilised mode. We acquired 9\,915 raw frames with a DIT of 0.89\,s, in a $2048 \times 1024$\,pixel format, resulting in a total exposure time of $\sim$3\,h, covering a field rotation of 124\,deg.
LMIRCam observations are typically obtained as data cubes composed of ramps, i.e. sequences of detector reads taken at uniform time intervals. The first read serves as the bias frame, while the last read corresponds to the full exposure time science image. The data were acquired using a nodding technique between two positions to subtract the high thermal background. Background subtraction was performed by subtracting the median of the frames from one nod position from each individual science frame in the opposite nod position. 
The frames were centred by determining the PSF centroid using a derivative approach. The centre positions were determined for the target in each nodding position by locating the position where the $X$ and $Y$ derivatives go to zero. Initial guesses were provided by the brightest pixel within predefined search regions corresponding to each nod position.
To construct the final temporal data cube, we binned the data by grouping ten consecutive frames into one in order to reduce the dataset size.
We processed the LMIRCam cube using different techniques optimised for either point-like sources or extended disc features. To enhance point-like sources, we applied PCA-ADI, selecting the number of PCs that maximised the S/N at the expected locations of the companions. We also tested a parallactic angle threshold for the PCA-ADI, where the PCA library is built from frames in which a planet at the separation of MWC~758~b or MWC~758~c would have rotated by $1 \times \rm FWHM$. Despite the large field rotation, the low throughput resulting from the suboptimal observing conditions limited the benefit of this approach. We also applied this parallactic angle threshold to the SHARK-VIS and SHARK-NIR datasets, similarly finding no improvement. In the visible, the speckle pattern varies significantly from frame to frame, so the PCA basis that we obtained by dropping frames for the rotation threshold is not as good as using the full sequence to reconstruct the PSF, even when the overall field rotation is large. For SHARK-NIR, also no improvement was found, since the parallactic angle variation is comparatively small.

To enhance the spiral disc features, we employed \texttt{VIP}'s full-frame PCA-IADI using the \texttt{vip\_hci.greedy.ipca\_fullfr} module. We used the method as described by \citet{Pairet_2021}. The PCA-IADI approach in \texttt{VIP} identifies significant astrophysical signals in the PCA-processed image. Then, it removes the detected signals from the rotated input cube before projecting them onto PCs. This process is repeated for \textit{n} iterations. With each iteration, the algorithm refines its estimation of true signals, gradually reducing geometric biases. For the images obtained using this technique, \textit{n}=3 iterations were sufficient to reach convergence in terms of structural recovery.

\section{Analysis and results}
\label{sec:Results}

\begin{figure*}[t!]
    \centering
    \subfloat{
        \includegraphics[width=0.32\textwidth]{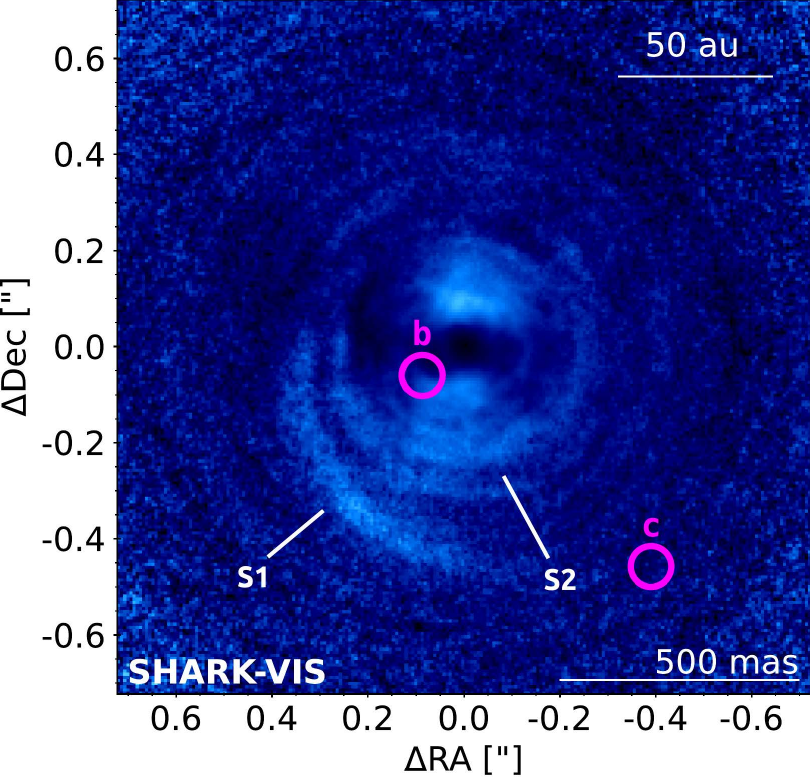}
    }
    \hspace{-2mm}
    \subfloat{
        \includegraphics[width=0.32\textwidth]{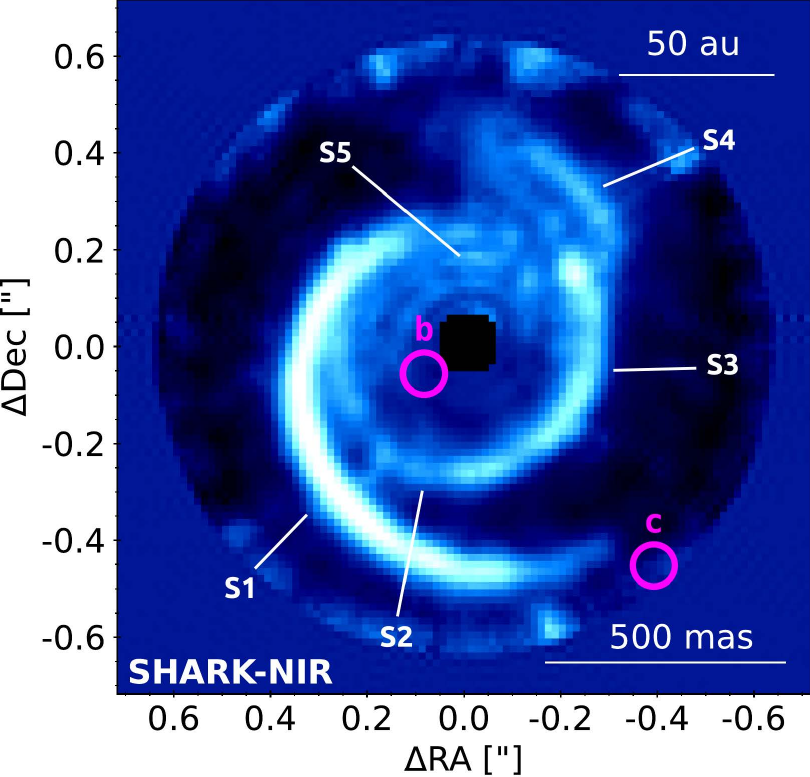}
    }
    \hspace{-2mm}
    \subfloat{
        \includegraphics[width=0.32\textwidth]{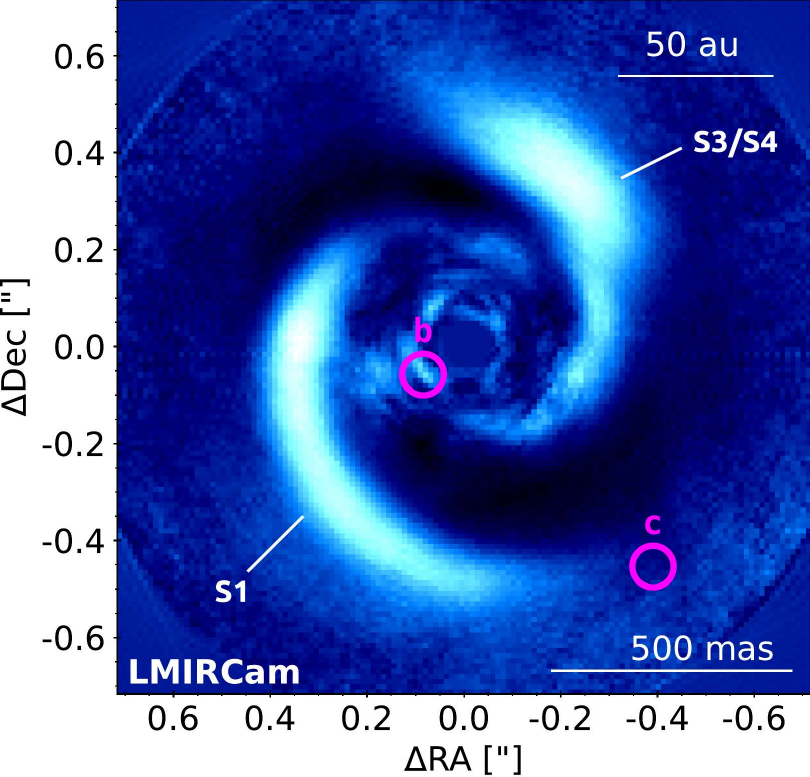}
    }
    \vspace{2mm}
    \subfloat{
        \includegraphics[width=0.32\textwidth]{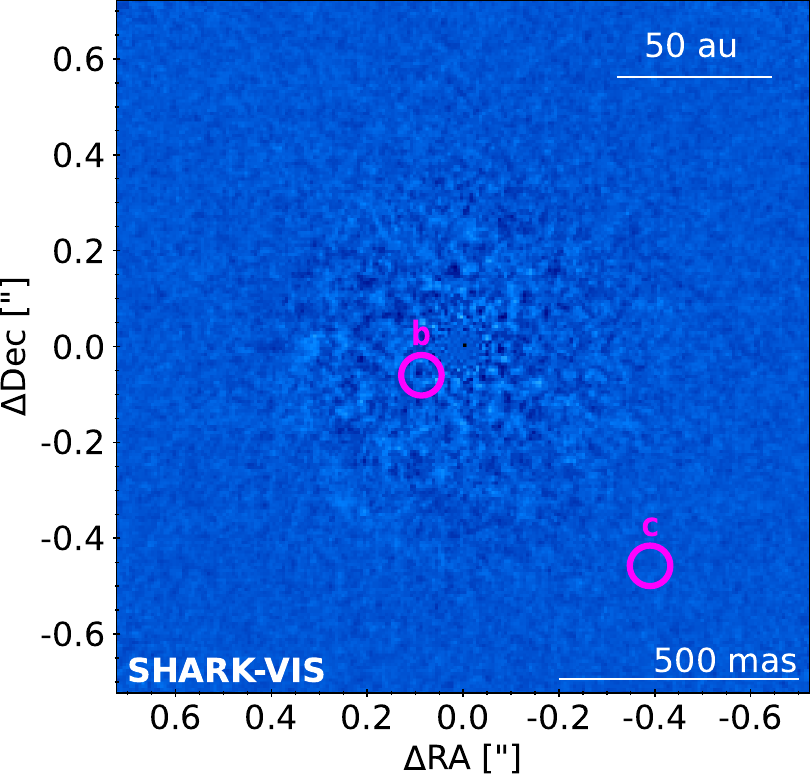}
    }
    \hspace{-2mm}
    \subfloat{
        \includegraphics[width=0.32\textwidth]{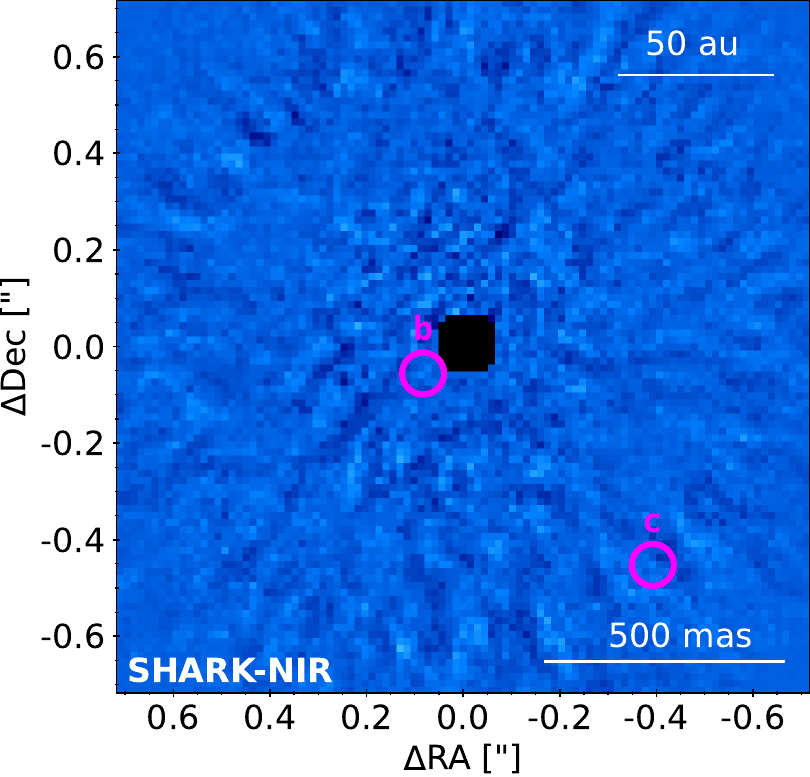}
    }
    \hspace{-2mm}
    \subfloat{
        \includegraphics[width=0.32\textwidth]{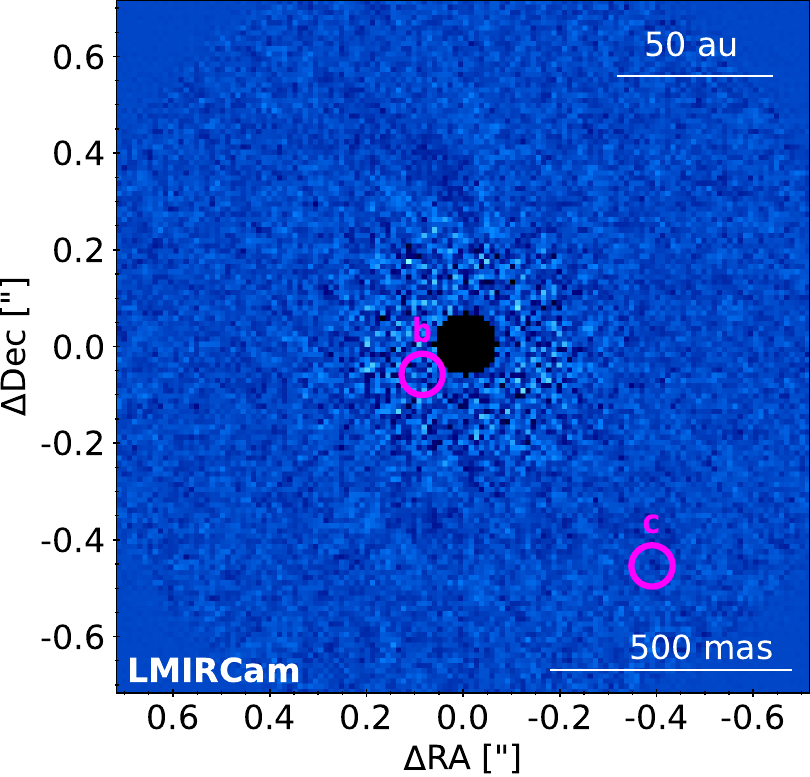}
    }

    \caption{Post-processed images of MWC~758 obtained with the LBT instruments. \textit{Top}: Reductions optimised for disc-feature recovery. \textit{Left}: SHARK-VIS H$\alpha$ (0.6563\,$\mu$m) image processed with PCA-IADI using 200 PCs. \textit{Middle}: SHARK-NIR $H$-band (1.65\,$\mu$m) RDI image processed with the data imputation technique. \textit{Right}: LMIRCam $L'$-band (3.8\,$\mu$m) image processed with PCA-IADI using two PCs. All top-row images have been normalised for the $r^{-2}$ decay in disc illumination. The two spiral arms (S1 and S3), the south-west arc (S2), and other substructures (S4 and S5) are marked.
    \textit{Bottom}: Reductions optimised for point-like source detection using PCA-ADI. 
    \textit{Left}: SHARK-VIS H$\alpha$ image obtained using 100~PCs. \textit{Middle}: SHARK-NIR $H$-band image obtained using 30~PCs. \textit{Right}: LMIRCam $L'$-band image obtained using 550~PCs. The positions of previously reported companion candidates are indicated by magenta circles. All images are oriented with north pointing up and east to the left.  The intensity scale and circle sizes are arbitrary.}
    \label{fig:MWC758results}
\end{figure*}

\subsection{Disc structures and companion search}

In Fig.~\ref{fig:MWC758results}, we show the results of our post-processing reductions, optimised either for disc feature recovery or for point-like source detection. In Appendix~\ref{appendix}, we show the results obtained with the other post-processing algorithms mentioned in the previous section.

Our post-processing optimised for disc feature recovery reveals spiral structures in all three instruments. The SHARK-VIS H$\alpha$ PCA-IADI image shows a disc spiral structure in which we can recognise the south-eastern spiral arm (S1) and the inner south-west arc (S2) at $\rho\sim0.2$--$0.3$\,arcsec, already detected at near-infrared wavelengths \citep{Grady_2013, Benisty2015, Boccaletti2021}, which we identified for clarity in the top-left panel of Fig.~\ref{fig:MWC758results}. Even this case results in a non-negligible self-subtraction of the spiral structures of the barely visible circumstellar disc. 

The SHARK-NIR $H$-band image obtained with RDI initialised with data imputation (Fig.~\ref{fig:MWC758results}, top-middle panel) reveals the south-east (S1) and north-west (S3) spiral arms, and their substructures previously reported by \citet{Benisty2015} and \citet{Boccaletti2021}. We recover the north-west arc (S4) that seems to be associated with the north-west spiral arm, the inner south-west arc (S2) also connecting the north-west spiral arm, and the substructures inside the spirals at the north (S5), also identified by \citet{Benisty2015}. 
The RDI initialised with data imputation method improves the over-subtraction in the inner region of the disc, in comparison with the PCA-ADI post-processing (Appendix \ref{appendix}). However, the final images are affected by high over-subtraction right at the expected location of MWC~758~b.

The LMIRCam $L'$-band PCA-IADI image (Fig.~\ref{fig:MWC758results}, top-right panel) similarly shows the two-arm spiral morphology, which appears more prominent at this wavelength, without the substructures visible in the $H$~band. This image is more affected by over-subtraction and higher noise than our SHARK-NIR images. 

Our search for point-like sources (Fig.~\ref{fig:MWC758results}, bottom row) found no significant detections at the reported locations of the candidate companions MWC~758~b ($\rho = 0.11$\,arcsec, $s\sim20$\,au, \citealt{Reggiani_2018}) or MWC~758~c ($\rho = 0.6$\,arcsec, $s\sim100$\,au, \citealt{Wagner_2019, Wagner_2023}), nor anywhere else in the field of view ($1.3 \times 1.3$\,arcsec), in the observations obtained with the three instruments.

\subsection{Detection limits}

\begin{figure*}[t!]
    \centering
    \includegraphics[width=\linewidth]{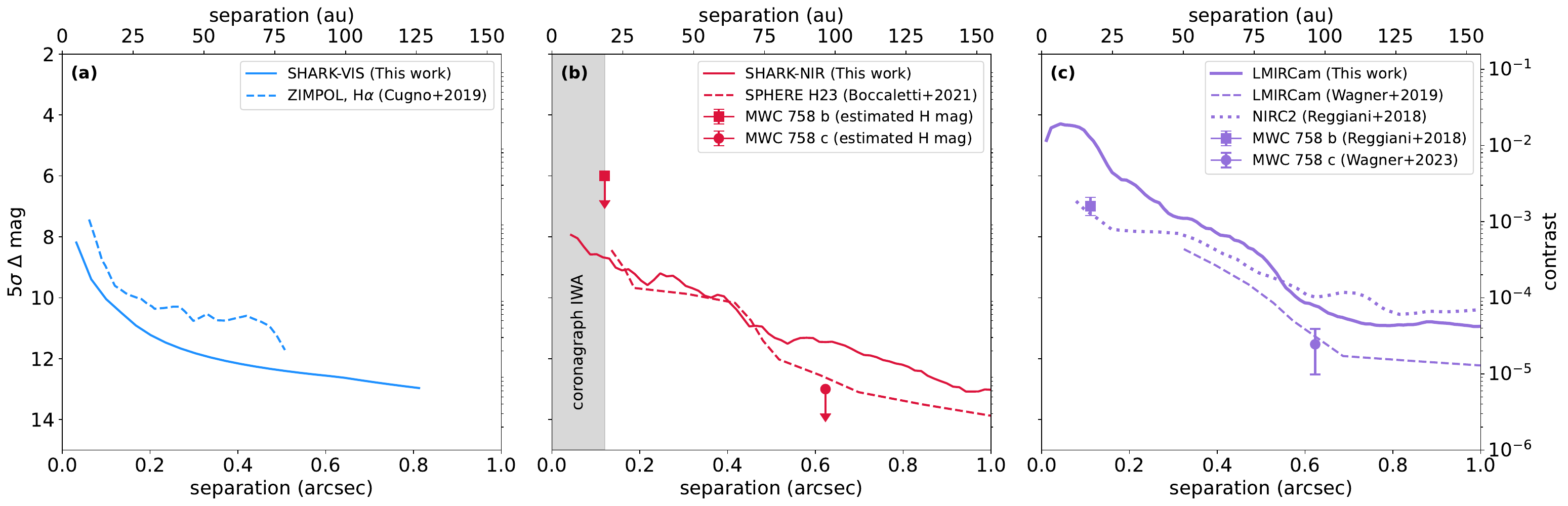}
    \caption{Five-sigma contrast as a function of angular separation from the central star for MWC~758 observations at (a) H$\alpha$, (b) $H$ band, and (c) $L'$ band. Solid lines represent the contrast curves for the LBT instruments: SHARK-VIS (blue), SHARK-NIR (red), and LMIRCam (purple). The dotted and dashed lines are contrast curves from other observations of the system in similar bands for comparison: SPHERE/ZIMPOL \citep{Cugno_2019}, SPHERE/IRDIS \citep{Boccaletti2021}, Keck/NIRC2 \citep{Reggiani_2018}, and LBT/LMIRCam \citep{Wagner_2019}. The contrast and separation of the companion candidates are indicated for MWC~758~b (squares) and MWC~758~c (circles). The contrast in the $H$~band for both companion candidates was estimated from evolutionary models while assuming no local extinction. The arrows indicate the direction in which the predicted contrasts would shift in the presence of extinction. Their lengths are arbitrary, as the amount of extinction in the disc is unknown.}
    \label{fig:detectionlimits}
\end{figure*}

We derived $5\sigma$ contrast curves for all instruments to evaluate the sensitivity of our observations and place an upper limit on the flux of possible companions in the system. Our general procedure for computing contrast limits is based on the small-sample statistics presented by \citet{Mawet_2014}. The best resulting $5\sigma$ contrast limit curves for each instrument are shown in Fig.~\ref{fig:detectionlimits}. While the overall methodology is similar across all instruments, we applied instrument-specific adjustments, which are described below.

First, we computed the median noise radial profile $P_{{\rm noise},r_i}$ of the PCA-ADI result in units of contrast. To do so, we subdivided the PCA-ADI median combined image into a set of concentric annuli and performed aperture photometry on 1-FWHM apertures angularly distributed along each annulus.
Then we injected a dense pattern of synthetic planets in the non-derotated frames at different separations and contrasts. To account for azimuthal variations, the synthetic companions were injected at different position angles. The number of synthetic planets per annulus was chosen so that all the planets were 2-FWHM away from each other. The synthetic planets were injected with contrasts proportional to the radial profile I(r) of the average stack before ADI,  $C_j(r_i)=\alpha_j I(r_i)$ (i.e. brighter fake companions at closer separations). The values of the proportionality factor $\alpha_j$ were chosen depending on the radial profile obtained for each instrument image. In the case of the SHARK-VIS and LMIRCam images, we used $\alpha_j$ from $10^{-1}$ down to $10^{-3}$. For SHARK-NIR, we injected synthetic planets with proportionality factors ranging from $10^{-3}$ down to $10^{-5}$. Then, we ran the corresponding post-processing algorithm with the same parameters used for the previous reduction. After post-processing, we measured aperture photometry for each synthetic planet injected to account for flux loss and scale $P_{{\rm noise},r_i}$.
In the case of the SHARK-VIS PCA-ADI images, we computed the average S/N of the planets for each annulus and $\alpha_j$ factor, S/N$(C_j, r_i)$, as the average of their photometries divided by their standard deviation. Hence, the S/N$(C, r)$ surface was interpolated to an S/N equal to 5 to obtain the final $5\sigma$ contrast limit curve $C(r)$. We chose the aperture that locally maximised the S/N for each annulus, aiming to be less affected by the underlying spiral structures. 

Such a procedure is not suitable for the PCA-IADI images, where the disc structure is visible and the residual speckle noise is no longer present. First, the presence of disc structures makes the contrast limit dependent on position angle. Furthermore, the lack of compact quasi-pointlike residuals from the speckle noise makes it unreliable that a fake planet is produced by the PCA-IADI process, making the analysis by annulus redundant. In this case, we applied the same procedure to measure the contrast limit for the PCA-IADI, with the difference that we computed the average S/N of the planets for each annulus and $\alpha_j$ as the average of their photometry S/N. For SHARK-VIS, we obtained the best contrast curve from the PCA-IADI median combined image (Fig.~\ref{fig:detectionlimits}, left panel).
For the SHARK-NIR and LMIRCam images, we computed the throughput of each synthetic planet as $\rm{\tau = P_{recovered}/P_{injected}}$. The throughput is the inverse 
of the flux loss and is used to correct the median noise radial profile for self-subtraction. We calculated the $5\sigma$ contrast limits as  $C(r)= 5 \times P_{{\rm noise},r}/ \tau$. In these cases, we obtained better contrast curves from our PCA-ADI median combined images (Fig.~\ref{fig:detectionlimits}, middle and right panels).

The detection limits of these observations show that SHARK-VIS achieves contrasts of $1\times10^{-4}$ ($\Delta$H$\alpha = 10$\,mag) at $s = 20$\,au ($\rho = 0.11$\,arcsec), and $1.6\times10^{-5}$ ($\Delta$H$\alpha = 12$\,mag) at $s = 100$\,au ($\rho = 0.6$\,arcsec). Our SHARK-NIR observations achieve contrasts of  $3.4\times10^{-4}$ ($\Delta H = 8.7$\,mag) at $s = 20$\,au ($\rho = 0.11$\,arcsec), and $2.5\times10^{-5}$ ($\Delta H = 11.5$\,mag) at $s = 100$\,au ($\rho = 0.6$\,arcsec). Our LMIRCam observations reach contrasts down to $9\times10^{-3}$ ($\Delta L' = 5.1$\,mag) at $s = 20$\,au ($\rho = 0.11$\,arcsec), and $8.3\times10^{-5}$ ($\Delta L' = 10.2$\,mag) at $s = 100$\,au ($\rho = 0.6$\,arcsec).

We derived the corresponding mass limits for potential companions employing the Bern EXoplanet-Cond (BEX-Cond) evolutionary model \citep{Marleau_2019}, assuming an age of 3.5\,Myr for the system and interpolating between models with minimum and maximum ages of 2.5\,Myr and 4.5\,Myr, respectively, to convert the contrast limits into minimum detectable companion masses. We found that SHARK-NIR was sensitive to objects down to 18\,M$_{\rm{Jup}}$ at $s = 20$\,au and down to 5.7\,M$_{\rm{Jup}}$ at $s = 100$\,au. At longer separations, we reached a minimum mass of 2\,M$_{\rm{Jup}}$. Our LMIRCam detection limits translate to companions with masses down to 7.5\,M$_{\rm{Jup}}$ at separations beyond $s = 80$\,au. These detection limits are not deep enough to have detected the planet candidates reported by \citet{Reggiani_2018} and \citet{Wagner_2023}, as shown in the right panel of Fig.~\ref{fig:detectionlimits} and Fig.~\ref{fig:probability_map}. 

These mass limits are model-dependent and the adopted evolutionary models do not account for extinction. Consequently, these masses correspond to unobscured companions whose observed emission originates entirely from their photospheres. While the level of extinction towards potential companions in this system is currently unconstrained, it is unlikely to be negligible. Any value of extinction would reduce the apparent brightness of a companion and therefore increase the corresponding mass. 
These limits also depend on the adopted system age, with older ages giving higher values for a given contrast. Adopting the oldest age estimate of 18\,Myr \citep{Luhman_2023} would raise the upper mass limits by approximately 20\,M$_{\rm{Jup}}$ at the separation of MWC~758~b and 5\,M$_{\rm{Jup}}$ at the separation of MWC~758~c.

\subsection{Detection probability maps}
\begin{figure}
    \centering
    \includegraphics[width=\linewidth]{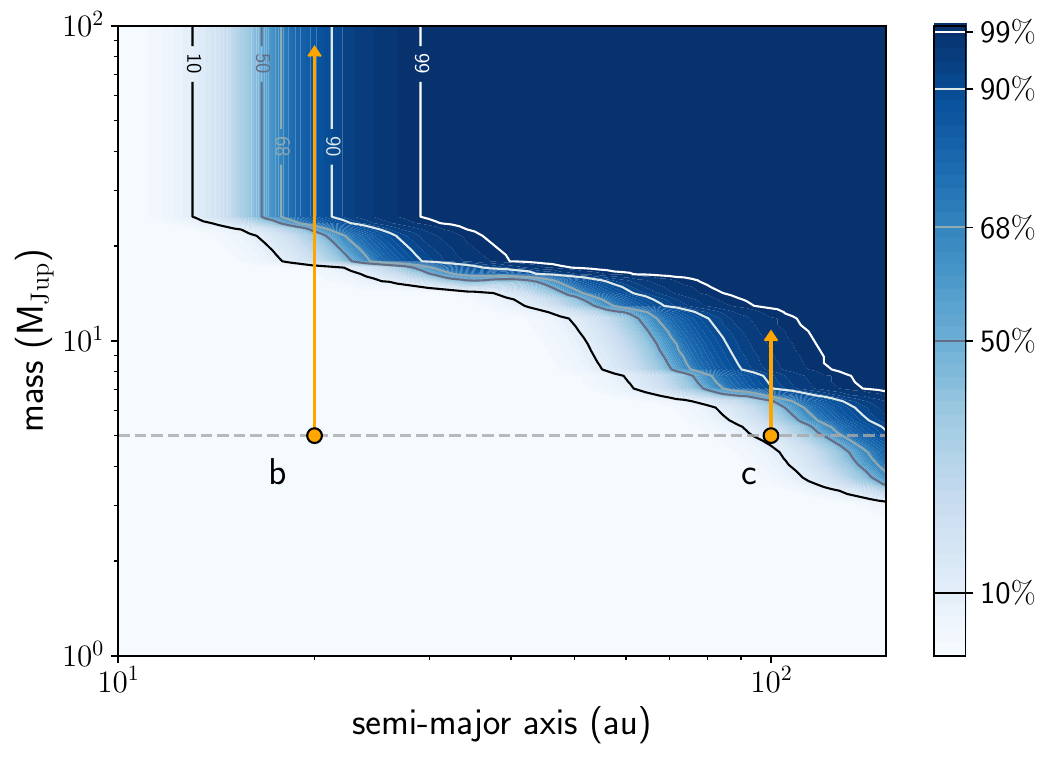} 
    \includegraphics[width=\linewidth]{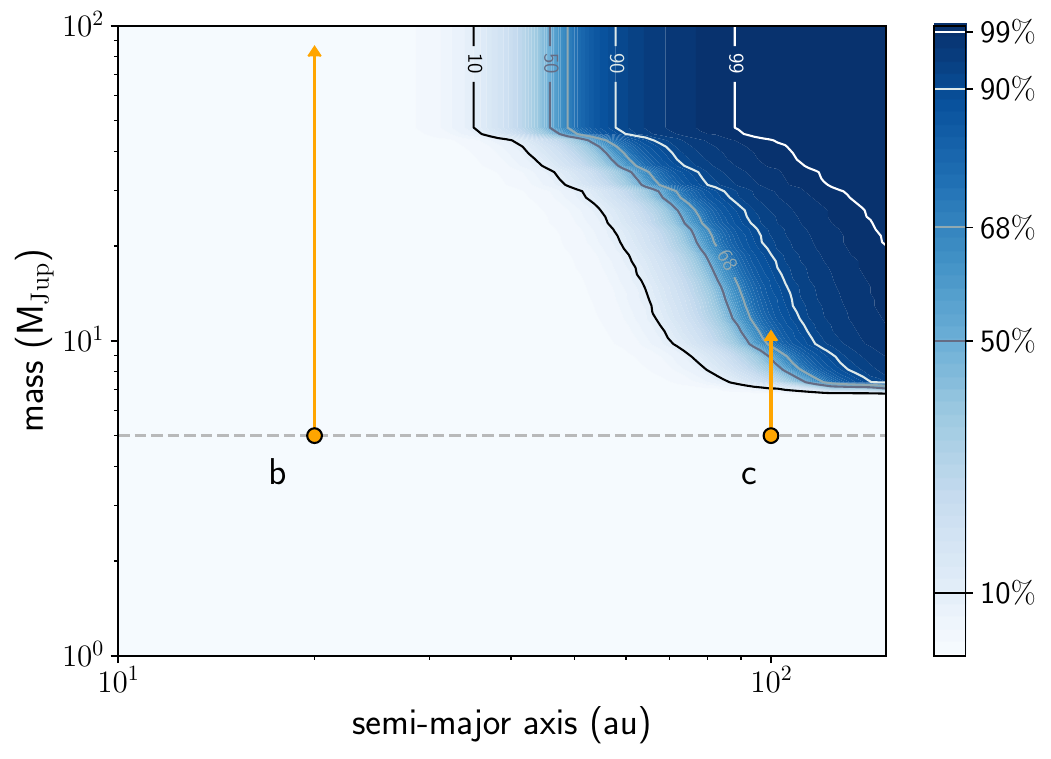}
    \caption{Probability maps for the detection of companions in the MWC~758 system with the SHARK-NIR (\textit{top}) and LMIRCam (\textit{bottom}) observations. The colour scale indicates the probability of detecting a companion assuming a uniform logarithmic distribution of semi-major axes and masses. The orange circles mark the separation and the approximate upper mass limit (5\,M$_{\rm{Jup}}$) considered for the previously reported candidate companions from \citet{Reggiani_2018} and \citet{Wagner_2023}. The contours outline regions of 10\%, 50\%, 68\%, 90\%, and 99\% detection probability.}
    \label{fig:probability_map}
\end{figure}

With the mass limits obtained in the previous section, we calculated probability maps using \texttt{MADYS} \citep{Squicciarini_2022} with the Exoplanet Detection Map Calculator (\texttt{Exo-DMC}\footnote{\url{https://github.com/mbonav/Exo_DMC}}; \citealt{Bonavita_2020}). This tool integrates information about the target stars with the instrument's detection limits to estimate the probability of detecting companions within a defined range of masses and physical separations.
\texttt{Exo-DMC} works by creating a grid of masses and physical separations of synthetic companions. A uniform distribution on a logarithmic scale was used for both the mass and semi-major axis. The tool then estimates the detection probability for each point on the mass-semi-major axis grid, based on the specified detection limits for each separation, generating detection probability maps. These maps indicate the probability that each synthetic companion is detected if its mass exceeds the defined limit.

We show the detection probability map for our SHARK-NIR and LMIRCam observations in Fig.~\ref{fig:probability_map}. Our SHARK-NIR observations (Fig.~\ref{fig:probability_map}, top panel) are sensitive to companions down to the inferred mass of the companion candidates, 3\,M$_{\rm{Jup}}$ at 50\% probability beyond $s = 120$\,au. At the expected separation of the candidates, the 50\% detection probability contour reaches masses down to 18\,M$_{\rm{Jup}}$ at $\rho = 0.11$\,arcsec ($s \sim 20$\,au, expected separation of MWC~758~b) and  down to 6\,M$_{\rm{Jup}}$ at $\rho = 0.6$\,arcsec ($s \sim 100$\,au, expected separation of MWC~758~c). Our LMIRCam observations (Fig.~\ref{fig:probability_map}, bottom panel) are sensitive to companions down to 7.5\,M$_{\rm{Jup}}$ beyond $s = 120$\,au, and 9\,M$_{\rm{Jup}}$ at $s = 100$\,au at 50\% probability. Both SHARK-NIR and LMIRCam observations are not sensitive to companions inside $s = 20$\,au. For SHARK-NIR this is the limit of the coronagraph (IWA$\sim$120\,mas), while for LMIRCam it is due to the high residual flux from the star and the disc that we cannot remove to unveil potential protoplanets embedded in the inner region of the disc. Considering an approximate upper mass limit for both protoplanet candidates of ${\sim\rm{5\,M_{Jup}}}$, following the photometry of \citet{Wagner_2023}, the estimates of \citet{Reggiani_2018}, and assumptions adopted in other works (e.g. \citealt{Zurlo_2020}), we confirm that the non-detection of these candidates in our near-infrared images is consistent with the limited contrast achieved in our observations. The limited contrast can be explained by the difference in weather conditions at each epoch, as our observations were taken under poorer seeing conditions than those of \citet{Reggiani_2018}, \citet{Wagner_2019} and \citet{Wagner_2023}. In addition, \citet{Wagner_2023} applied SDI on the ADI cubes (ASDI) to boost contrast, which likely contributes to their deeper detection limits compared to ours. Nevertheless, our SHARK-NIR observations allowed us to reject stellar companions as close as $s = 20$\,au. The possibility that the candidate companions are more massive but affected by local extinction in the disc is discussed in the following section.

\subsection{Companion properties from evolutionary models}
\label{sec:companion properties}

To analyse the nature of the companion candidates MWC~758~b and MWC~758~c reported by \citet{Reggiani_2018} and \citet{Wagner_2023}, respectively, we used the AMES-Cond \citep{Baraffe_2003}, AMES-Dusty \citep{Chabrier_2000} and BEX-Cond \citep{Marleau_2019} evolutionary models to estimate the expected $H$-band magnitude of both companion candidates given their observed $L'$ band magnitudes. First, we explored all the models, including the BEX-Cond cold, warm, hot, and hottest models over a range of ages from 1.5 to 18\,Myr, to account for the possibility that the system is older than 3.5\,Myr, for a companion mass ranging from 1 to 14\,M$_{\rm{Jup}}$. 
We found that no model can reproduce the observed $L'$ magnitude of MWC~758~b \citep{Reggiani_2018}, because the magnitudes predicted by the models are fainter than the observed ones. This discrepancy suggests that the companion candidate is more massive. However, such an interpretation must be viewed in the context of uncertainties in current evolutionary models and the limited constraints on the photometric variability of the system. Furthermore, we found that only the warm, hot, and hottest models can reproduce similar $L'$ absolute magnitudes for planetary-mass companions consistent with those expected for planetary-mass companions with the luminosity of MWC~758~c \citep{Wagner_2019}. As (sub)stellar companions are disfavoured by our and previous high-contrast imaging (e.g. \citealt{Boccaletti2021, Wagner_2019, Wagner_2023, Wagner_2024}), and assuming that the companions and the level of extinction are not strongly variable, we exclude the cold models from our analysis.
Then, we explored the AMES-Cond and AMES-Dusty models for the same age range as before, but this time without imposing prior constraints on the companion mass. We retrieved only the set of parameters that better match the observed $L'$ magnitudes for both companions. 
For MWC~758~b ($\Delta L' = 7$\,mag, \citealt{Reggiani_2018}), both the AMES-Cond and AMES-Dusty models predict an $H$-band contrast of $\Delta H \sim 6$\,mag, which falls above the sensitivity range of our SHARK-NIR observations (Fig.~\ref{fig:detectionlimits}, middle panel). This contrast corresponds to an object with a mass of 78--86\,M$_{\rm{Jup}}$. This means the point-like source detected by \citet{Reggiani_2018} cannot be produced by a planetary-mass companion unless the $L'$ band emission is dominated by a non-photospheric contribution such as circumplanetary disc emission or thermal radiation from shocked accreting material, which is not accounted for in the models. 
For MWC~758~c ($\Delta L' = 12.5$\,mag, \citealt{Wagner_2019}), the AMES-Cond model predicts a contrast of $\Delta H \sim 13$\,mag in the $H$~band for a companion reproducing the observed $L'$ magnitude, which lies beyond the sensitivity of high-contrast imaging observations to date in the $H$~band. With the AMES-Dusty model, the observed $L'$ magnitude can be reproduced by companions more massive than 13\,M$_{\rm{Jup}}$ at an age of $\sim$3\,Myr, which are already ruled out by our (and previous) detection limits; or by a planetary-mass companion of $\sim$3\,M$_{\rm{Jup}}$ for a system age of 4--5\,Myr, which falls below our detection limits, as shown in the middle panel of Fig.~\ref{fig:detectionlimits}. Our observations, therefore, can neither confirm nor rule out the presence of MWC~758~c, but they are consistent with a 3\,M$_{\rm{Jup}}$ protoplanet and thus in agreement with previous constraints (\citealt{Wagner_2023}, \citeyear{Wagner_2024}). 

\begin{figure}
    \centering
    \includegraphics[width=0.95\linewidth]{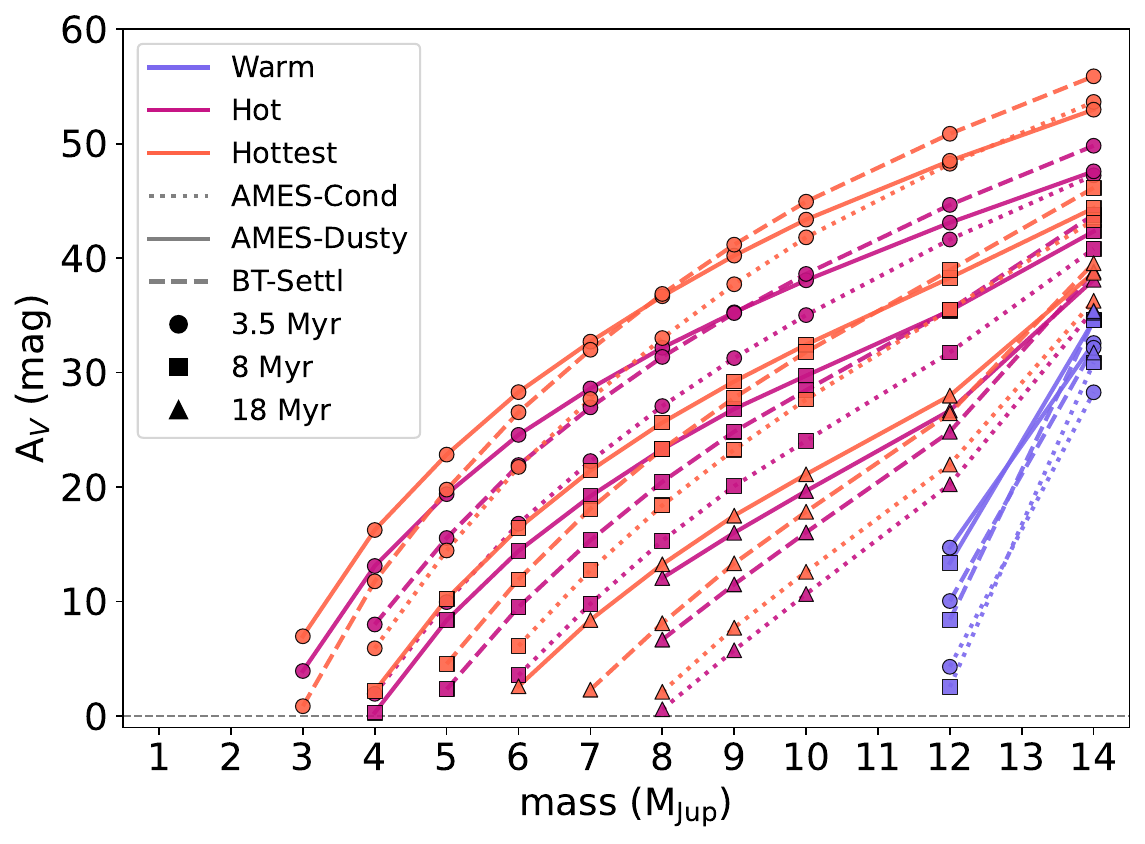}
    \caption{Required extinction to reproduce the observed magnitude of the companion candidate MWC~758~c for companion masses between 1 and 14\,M$_{\rm Jup}$, according to different evolutionary models.}
    \label{fig:Av_vs_mass}
\end{figure}

Extrapolating the observed $L'$-band magnitudes to the $H$-band using unobscured evolutionary models may overestimate the expected $H$-band brightness if the companions are embedded in dust. We therefore investigated whether additional extinction could reconcile the $L'$-band detections with the $H$-band non-detections while remaining physically consistent with evolutionary model predictions. We calculated the extinction required to match the observed magnitudes of the companion candidates for masses between 1 and 14\,M$_{\rm Jup}$ over the same age range as above. For MWC~758~b, no combination of extinction and companion mass can simultaneously reproduce the observed $L'$ magnitude and remain consistent with a planetary-mass object in the explored evolutionary models. In the case of MWC~758~c, cold models cannot reproduce the observed luminosity, as they would require negative extinction values, which is unphysical. In contrast, hot and warm models can reproduce the observed luminosity for extinction values of $A_V = 0$--56\,mag and masses of 2--14\,M$_{\rm{Jup}}$. The plausible combinations of mass and extinction are shown in Fig.~\ref{fig:Av_vs_mass}.
For an 18\,Myr old system and considering a hot-start scenario, the minimum mass for a planetary-mass companion at the separation of MWC~758~c is 8\,M$_{\rm{Jup}}$ for $A_V = 0$\,mag. Older ages do not change this overall picture, but simply expand the range of viable, more massive, less extincted companions. Cold-start models remain unphysical in all cases. Extrapolating our SHARK-NIR detection limits to this age, accounting for the 5\,M$_{\rm{Jup}}$ increase at this separation, we can rule out companions more massive than 11\,M$_{\rm{Jup}}$, which is at the limit of the sub-stellar regime. The non-detection of such a massive companion may therefore favour a younger age for the system.

\subsection{H$\alpha$ accretion rate estimates}

The first reported H$\alpha$ detection of a protoplanet candidate was LkCa~15~b \citep{Sallum_2015}, providing early evidence of ongoing accretion onto a forming planet. However, because the candidate lies close to the inner disc, the origin of the observed emission remains debated \citep{Mendigutia_2018}. Targeted surveys of transition discs have searched for actively accreting companions \citep{Cugno_2019, Zurlo_2020}. To date, the only confirmed accreting protoplanets detected through H$\alpha$ emission are PDS~70~b and c \citep{Wagner_2018, Haffert_2019}, and WISPIT~2b \citep{Close_2025}. Despite significant observational efforts, no additional accreting protoplanets have been confirmed in other systems, suggesting that companions in these discs fall below current sensitivity thresholds, experience variable accretion \citep{Zhou_2025}, are obscured by circumplanetary dust \citep{Chen_2022}, or are obscured by dust from the protoplanetary disc \citep{Cugno_2025}. In addition, the detectability of H$\alpha$ emission may depend on the viewing geometry of the system \citep{Close_2025}. 

The non-detection of point-like sources in our SHARK-VIS H$\alpha$ images allowed us to place upper limits on the accretion luminosity and mass accretion rate of any potential embedded protoplanets. It is important to note, however, that these upper limits depend on two key assumptions. First, the local extinction towards a companion. Any protoplanet embedded in the disc may suffer from significant local extinction. Any non-zero $A_V$ would increase the H$\alpha$ flux, and consequently, $L_\mathrm{acc}$ and $\dot{M}_\mathrm{acc}$. Second, the upper limits on $\dot{M}_\mathrm{acc}$ depend on the assumed protoplanet mass and radius. In this work we adopted $M_\mathrm{p} = 5\,M_\mathrm{Jup}$ and $R_\mathrm{p} = 1.47\,R_\mathrm{Jup}$, following \citet{Zurlo_2020}. Any lower mass value would yield a higher mass accretion rate. For these reasons, the values presented in this section should not be interpreted as true upper limits on $L_\mathrm{acc}$ and $\dot{M}_\mathrm{acc}$, as the extinction towards any possible companion, mass and radius are unknown. We adopted these assumptions to compare our results directly with those of \citet{Zurlo_2020}. In addition, our H$\alpha$ non-detections do not benefit from SDI. The high residual speckle noise present in the continuum channel limits our ability to confidently detect or exclude the presence of an H$\alpha$-emitting protoplanet in formation.

Another consideration in interpreting H$\alpha$ non-detections is the choice of accretion model used to convert line luminosity into accretion luminosity and mass accretion rate. Previous H$\alpha$ surveys of MWC~758 \citep{Zurlo_2020} used the empirical $L_\mathrm{acc}$--$L_\mathrm{H\alpha}$ relations of \citet{Rigliaco_2012}. These relations are derived from observations of T~Tauri stars undergoing magnetospheric accretion, where infalling material is channelled along magnetic field lines onto the stellar surface. This process requires ionisation temperatures of several thousand kelvins. Whether such conditions hold in the circumplanetary environment remains uncertain. \citet{Aoyama_2021} presented an alternative theoretical framework based on accretion shock models specifically calibrated for planetary-mass objects. 

To convert our SHARK-VIS contrast curve into upper limits on the H$\alpha$ flux of a potential companion, we first estimated the stellar H$\alpha$ flux within our 10\,\AA~filter. We used the \textit{Gaia} low-resolution spectrum of MWC~758, which yielded a specific flux of $\sim$1.1$\times10^{-12}$\,erg\,s$^{-1}$\,cm$^{-2}$\,\AA$^{-1}$ at the H$\alpha$ wavelength. Integrating over the filter width of 10\,\AA, this gave a total stellar flux of $\sim$1.1$\times10^{-11}$\,erg\,s$^{-1}$\,cm$^{-2}$. This is consistent with the value reported by \citet{Huelamo_2018}, who measured a line flux of 1.3$\times10^{-11}$\,erg\,s$^{-1}$\,cm$^{-2}$ from a higher resolution spectrum. We therefore adopted a reference stellar flux of $\sim$1.2$\times10^{-11}$\,erg\,s$^{-1}$\,cm$^{-2}$, corresponding to the average of these two estimates, and multiplied it by the contrast curve to obtain upper limits on the companion H$\alpha$ line flux as a function of separation. We note that no simultaneous stellar spectrum was obtained during our SHARK-VIS observations, so stellar variability introduces an additional source of uncertainty in this conversion. We assumed negligible extinction in the conversion from contrast to H$\alpha$ flux.

Then, following \citet{Aoyama_2021}, the line luminosity was first computed from the measured line flux $F_\mathrm{line}$ and the \textit{Gaia} distance $D$ as:

\begin{equation}
    L_\mathrm{line} = 4\pi D^2 F_\mathrm{line}.
\end{equation}

The accretion luminosity was then derived from the H$\alpha$ line luminosity using the $L_\mathrm{acc}$--$L_\mathrm{H\alpha}$ relation:

\begin{equation}
    \log\!\left(\frac{L_\mathrm{acc}}{L_\odot}\right) = b + a \times 
    \log\!\left(\frac{L_\mathrm{H\alpha}}{L_\odot}\right),
\end{equation}

with $a = 0.95$ and $b = 1.61$ \citep{Aoyama_2021}.

\begin{figure}
    \centering
    \includegraphics[width=\linewidth]{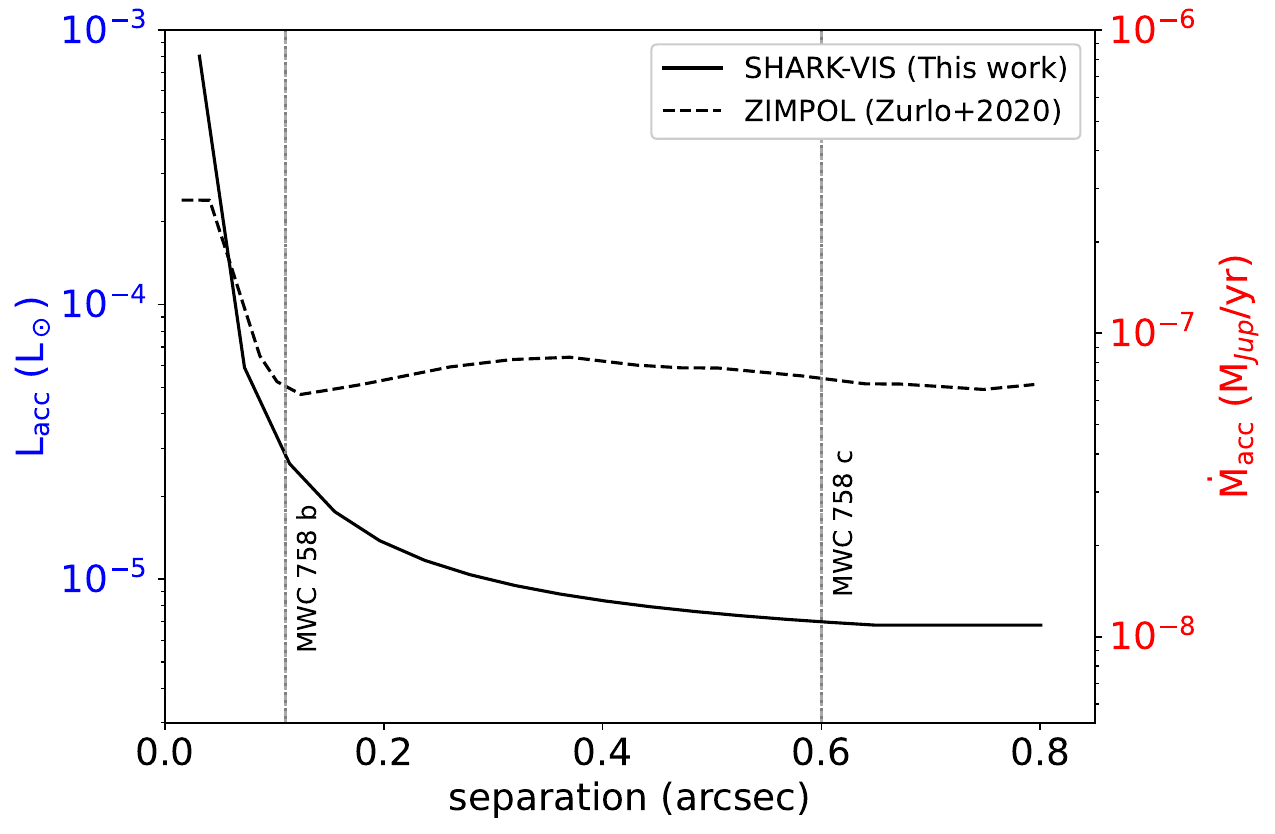}
    \caption{Upper limits on the accretion luminosity (left axis) and mass accretion rate (right axis) for a hypothetical 5\,M$_{\rm{Jup}}$ protoplanet in the MWC~758 system as a function of separation from the central star, derived from SHARK-VIS H$\alpha$ observations and converted using the \citet{Aoyama_2021} $L_\mathrm{acc}$--$L_\mathrm{H\alpha}$ relation. For comparison, the limits from previous H$\alpha$ studies of this system from \citet{Zurlo_2020} are overlaid (dashed curve).} 
    \label{fig:Lacc}
\end{figure}

The accretion luminosity was subsequently converted into a mass accretion rate using the 
standard relation from \citet{Rigliaco_2012}:

\begin{equation}
    \dot{M}_\mathrm{acc} = \left(1 - \frac{R_p}{R_\mathrm{in}}\right)^{-1} 
    \frac{L_\mathrm{acc}\,R_p}{G M_p} \approx 1.25\,\frac{L_\mathrm{acc}\,R_p}{G M_p},
\end{equation}

where $M_p$ = 5\,M$_{\rm{Jup}}$ and $R_p$ = 1.47\,R$_{\rm{Jup}}$ for a hypothetical embedded companion, as in \citet{Zurlo_2020}. The resulting upper limits on accretion luminosity and mass accretion rate as a function of angular separation are shown in Fig.~\ref{fig:Lacc}.

Our SHARK-VIS observations improve upon the previous H$\alpha$ limits of \citet{Zurlo_2020} by nearly an order of magnitude at most separations. At the location of the protoplanet candidate MWC~758~c, we reached a mass accretion rate upper limit of $\sim$$10^{-8}$\,$\mathrm{M_{Jup}}$\,yr$^{-1}$, comparable to the measured accretion rate of PDS~70~b (${\rm{M_p=3.2\,M_{Jup}}}$, $\dot{M}_\mathrm{acc}\sim$2$\times10^{-8}$\,${\mathrm{M_{Jup}}}\,$yr$^{-1}$) and c (${\rm{M_p=7.5\,M_{Jup}}}$, $\dot{M}_\mathrm{acc}\sim$$10^{-8}$\,$\mathrm{M_{Jup}}$\,yr$^{-1}$, \citealt{Haffert_2019}). At the location of MWC~758~b, our limits reach $\sim$4$\times10^{-8}$\,$M_\mathrm{Jup}$\,yr$^{-1}$. We note that translating these upper limits into the framework of \citet{Rigliaco_2012} yields values approximately one order of magnitude lower ($\sim$$10^{-9}$\,$M_\mathrm{Jup}$\,yr$^{-1}$). 

As discussed in \citet{Zurlo_2020} and \citet{Aoyama_2021}, the $L_\mathrm{acc}$--$L_\mathrm{H\alpha}$ relation from planetary accretion shock models yields higher $L_\mathrm{acc}$ for a given $L_\mathrm{H\alpha}$ than the stellar-derived relation of \citet{Rigliaco_2012}, resulting in higher upper limits on $\dot{M}_\mathrm{acc}$. Adopting the framework of \citet{Aoyama_2021}, the previous limits of \citet{Zurlo_2020} translate to $\sim$7$\times10^{-8}$\,M$_\mathrm{Jup}$\,yr$^{-1}$, compared to our improved limit of $\sim$$10^{-8}$\,M$_\mathrm{Jup}$\,yr$^{-1}$ at the location of MWC~758~c.

\section{Discussion}
\label{sec:Discussion} 

\subsection{Nature of MWC~758~b}

Our detection limits are not deep enough to directly constrain the properties of MWC~758~b from our observations alone. However, using the contrast values reported by \citet{Reggiani_2018} ($\Delta L' = 7$\,mag), we estimated the expected $\Delta H$ magnitude this companion would produce. On the one hand, we found that the reported $\Delta L'$ magnitude could be produced by a companion of $78 \leq M_{\rm p} \leq 86\,\rm{M_{Jup}}$, and $T_\mathrm{eff} \ge 2700$\,K, assuming a stellar age of 3.5\,Myr. A companion this massive would have a corresponding contrast in the $H$~band of $\Delta H = 6$\,mag, implying that MWC~758~b should have been detected in our SHARK-NIR images. 
On the other hand, we found that a less massive (or colder) companion cannot reproduce the observed $\Delta L'$ magnitude of \citet{Reggiani_2018}, even when adopting older stellar ages and including extinction effects. These results disfavour the planetary companion scenario. In addition, the non-detection of MWC~758~b in our H$\alpha$ images disfavours a non-photospheric origin for the observed $L'$ signal.
The non-detection of point-like sources at the expected separation of MWC~758~b suggests that the source reported by \citet{Reggiani_2018} is neither a star, which would have been detected in our images, nor a protoplanet, as no viable companion mass can simultaneously reproduce the observed $L'$ contrast and remain undetected in the $H$~band. We note that the possibility that the point-like source detected by \citet{Reggiani_2018} was caused by the post-processing or instrumental artefacts remains plausible.

\subsection{Nature of MWC~758~c}

For MWC~758~c, our SHARK-NIR non-detection places an upper mass limit of 5.7\,M$_{\rm{Jup}}$ on this candidate, assuming no local extinction. Using the $\Delta L'$ magnitude reported by \citet{Wagner_2019} ($\Delta L' = 12.5$\,mag), we found that the observed $L'$ signal can be reproduced by a companion with a mass of $M\sim 3\,\mathrm{M_{Jup}}$ and an effective temperature of $T_{\mathrm{eff}} \gtrsim 940\,\mathrm{K}$ for a 3.5\,Myr star. The obtained mass is consistent with the constraints reported by \citeauthor{Wagner_2023} (\citeyear{Wagner_2023}, \citeyear{Wagner_2024}). However, the corresponding effective temperature appears difficult to reconcile with the cold-start scenario suggested by \citet{Wagner_2023}. A companion with the properties mentioned above would have a contrast of $\Delta H = 13$\,mag, placing it beyond the sensitivity of all high-contrast imaging observations to date, naturally explaining all previous non-detections in the $H$~band. Our H$\alpha$ limits are consistent with either low or absent accretion activity at the location of MWC~758~c, and the derived upper limit on the mass accretion rate of $\sim10^{-8}$\,M$_\mathrm{Jup}$\,yr$^{-1}$ is comparable to accretion rates measured for confirmed protoplanets such as PDS~70~b and c \citep{Haffert_2019}. Our derived accretion limits imply that MWC~758~c may accrete at a rate below our detection threshold, that no accretion is ongoing at this epoch, or that the extinction at that location is high. The possibility of a lower-mass or highly extincted companion also cannot be excluded. Our observations therefore neither confirm nor rule out the presence of MWC~758~c. 

\subsection{Combined imaging and astrometric constraints}

\begin{figure}
    \centering
    \resizebox{\hsize}{!}{\includegraphics{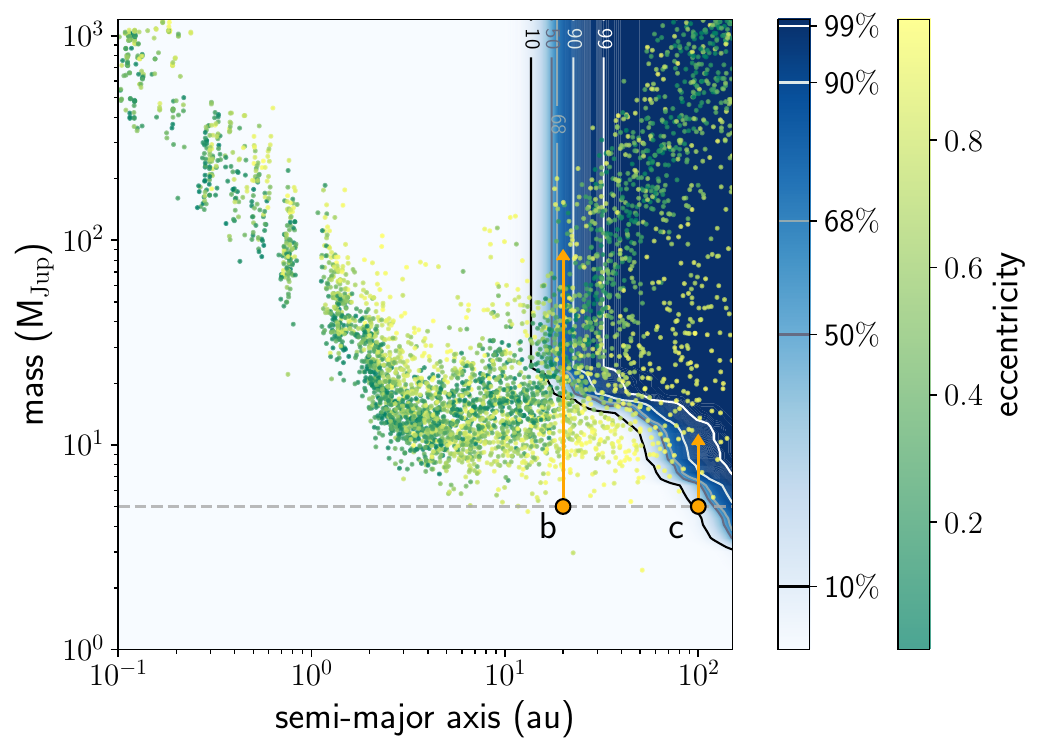}}
    \caption{Combined mass and separation constraints for companions in the MWC~758 system from SHARK-NIR $H$-band images (blue region) and G23H astrometry (green points coloured by eccentricity, from \citealt{Blakely_2026}). The orange points mark the reported separations and estimated upper mass limits of MWC~758~b and MWC~758~c.}
    \label{fig:SN+G23H}
\end{figure}

Figure~\ref{fig:SN+G23H} shows the constraints from our SHARK-NIR $H$-band observations together with the astrometric constraints from \citet{Blakely_2026}. Imaging constraints can rule out some astrometric solutions, such as the greater masses ($\rm{M_p} \geq \rm{10\,M_{Jup}}$) at longer separations ($s \geq 20$\,au). A potential companion in the inner region of the system is consistent with either a stellar companion at close separation (within $s\sim2$\,au) or a sub-stellar companion in the 2--20\,au range. For further out companions, some solutions from \citet{Blakely_2026} might be consistent with a planetary-mass companion at $s \sim 100$\,au.  We note that the astrometric signal in the MWC~758 system may not necessarily be produced by the presence of a companion and could instead arise from a centroid modulation from stellar activity or stellar accretion.

\section{Conclusion}
\label{sec:Conclusions}

We have presented a multi-wavelength high-contrast imaging study of MWC~758 in the H$\alpha$, $H$, and $L'$ bands using the SHARK-VIS, SHARK-NIR, and LMIRCam instruments at the LBT. We reduced the data with several algorithms, aiming to optimise point-like source detection and disc feature recovery. For point-like source detection, we applied PCA-ADI to maximise the S/N of point-like sources at the expense of an increased disc feature self-subtraction. For disc feature recovery, we applied PCA-IADI, PCA-IRDI, and RDI initialised with data imputation to better preserve disc structures.  

Our SHARK-NIR $H$-band observations resolved the two-spiral-arm structure of the MWC~758 protoplanetary disc and the substructures in the northern spiral arm. We also recovered the two spiral arms in the LMIRCam $L'$ observations, although we could not distinguish the substructures. In contrast, we did not recover the full spiral structures in our H$\alpha$ reductions. However, part of the southern spiral arm is visible due to scattered light. 

These observations did not reveal conclusive evidence of any companion candidate within the detection limits of these instruments, including the previously reported protoplanet candidates MWC~758~b ($\Delta L' = 7$\,mag, $\rho=0.11$\,arcsec) detected by \citet{Reggiani_2018} and MWC~758~c ($\Delta L' = 12.5$\,mag, $\rho=0.6$\,arcsec) detected by \citet{Wagner_2019}. With SHARK-NIR, we reached contrast levels of $\Delta H = 8.7$\,mag at 0.11\,arcsec, and $\Delta H = 11.5$\,mag at 0.6\,arcsec. With LMIRCam, we reached contrast levels of $\Delta L' = 5.1$\,mag at 0.11\,arcsec, and $\Delta L' = 10.2$\,mag at 0.6\,arcsec. We used the BEX-Cond evolutionary models to convert the contrast limits into upper limits for the companion masses. At separations around 100\,au, where we expected MWC~758~c to be, our $H$-band observations reached a contrast that corresponds to companions down to $\sim$5.7\,M$_{\rm{Jup}}$ under these models, assuming no local extinction.

Our SHARK-VIS H$\alpha$ observations provide the deepest apparent accretion luminosity limits obtained for this system to date, improving previous constraints by approximately one order of magnitude. 
Although the continuum channel could not be used, this does not appear to be a major limitation for our results, as we still reached deep contrast levels with our PCA-IADI reduction of the H$\alpha$ channel alone.
We did not find evidence of ongoing accretion at the positions of the proposed companions. Using accretion shock models appropriate for planetary-mass objects from \citet{Aoyama_2021}, we derived upper limits on the mass accretion rate of $\sim$10$^{-8}$\,M$_{\rm{Jup}}$\,yr$^{-1}$ for a 5\,M$_{\rm{Jup}}$ companion at the location of MWC~758~c.

Our results disfavour the planetary interpretation of MWC~758~b. Reproducing the $\Delta L'$ contrast reported by \citet{Reggiani_2018} requires a companion massive enough to have already been detected in our SHARK-NIR $H$-band images and an even higher mass if the system is older. Adding extinction to reconcile such a massive companion with our non-detections also fails to give a consistent solution. For MWC~758~c, our observations place an upper mass limit of 5.7\,M$_{\rm{Jup}}$. Adding the constraints from \citet{Blakely_2026}, the spiral arm driver is consistent with a close-in stellar companion or a sub-stellar companion at separations closer than 20\,au.

The combination of SHARK-VIS, SHARK-NIR, and LMIRCam observations showcases the power of LBT's multi-wavelength simultaneous imaging capability for protoplanetary disc research. While we found no evidence of the previously reported planetary companion candidates, our deep H$\alpha$ limits provide the strongest constraints to date on accretion activity from forming planets in this system. Future observations with other instruments, such as ERIS at the Very Large Telescope or next-generation instruments such as METIS at the Extremely Large Telescope, will be required to probe the Jupiter-mass regime at separations $s \leq 20$\,au and definitively test whether planetary companions are responsible for the spiral morphology of the MWC~758 disc.

\section*{Data availability}

SHARK-NIR and LMIRCam raw files are publicly available in the LBTO archive (\url{https://archive.lbto.org}) under the object name `MWC~758'. SHARK-VIS raw files will be made publicly available after the proprietary period. Post-processed images produced with the different PSF-subtraction algorithms are available at \url{https://zenodo.org/records/23678231}. Intermediate files can be made available upon request to the PIs.

\begin{acknowledgements}
We thank the anonymous referee for their detailed review of this manuscript and their valuable comments, which helped improve the paper.
We thank Dr.~G.~Cugno, Dr.~G.~Marleau, and Dr.~D.~Blakely for useful discussions that helped this work. We thank Dr.~S.~R.~Vaughan for proofreading this manuscript.
This paper makes use of data obtained with the Large Binocular Telescope (LBT). The LBT is an international collaboration among institutions in the United States, Italy, and Germany. LBT Corporation partners are: The University of Arizona on behalf of the Arizona university system; Istituto Nazionale di Astrofisica, Italy; LBT Beteiligungsgesellschaft, Germany, representing the Max-Planck Society, the Astrophysical Institute Potsdam, and Heidelberg University; The Ohio State University, and The Research Corporation, on behalf of The University of Notre Dame, University of Minnesota, and University of Virginia.
We thank Dr. Tom Herbst from MPIA-Heidelberg and the LINC-NIRVANA team for sharing part of their instrument control SW to operate the motorised axis of SHARK-NIR. We also express our appreciation to NASA and Dr. Marcia Rieke, the Principal Investigator of JWST/NIRCam, for granting us the opportunity to utilise one of the NIRCam spare detectors as the primary detector for the SHARK-NIR scientific camera. Additionally, we acknowledge the significant contribution of the ALTA Center (alta.arcetri.inaf.it) forecasts, generated using the Astro-Meso-Nh model. Initialisation data of the ALTA automatic forecast system is sourced from the General Circulation Model (HRES) of the European Centre for Medium-Range Weather Forecasts.
V.D. acknowledges financial contribution from PRIN-MUR POPS 2022YP5ACE and INAF Minigrant 2024 MUGS.
S.A. acknowledges PRIN-MUR POPS 2022YP5ACE and INAF Minigrant MUSHROOMS.
\end{acknowledgements}

\bibliographystyle{aa}
\bibliography{references_clean}

\begin{appendix}

\onecolumn
\section{Final reduced images obtained with other algorithms}
\label{appendix}

\begin{figure}[h!]
    \centering
    \begin{subfigure}{0.35\textwidth}
        \centering
        \includegraphics[width=\linewidth]{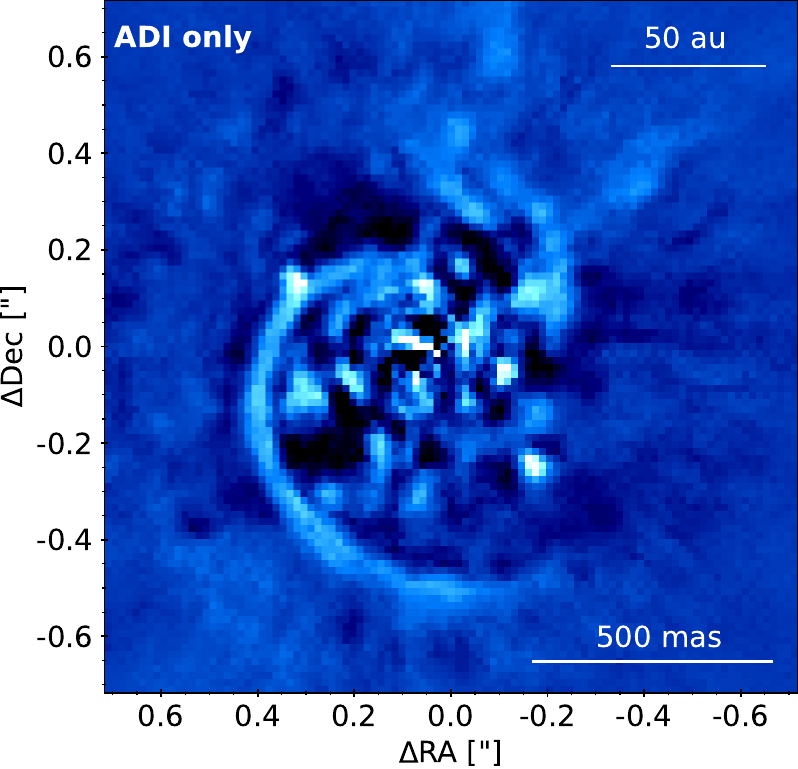}
    \end{subfigure}
    \begin{subfigure}{0.35\textwidth}
        \centering
        \includegraphics[width=\linewidth]{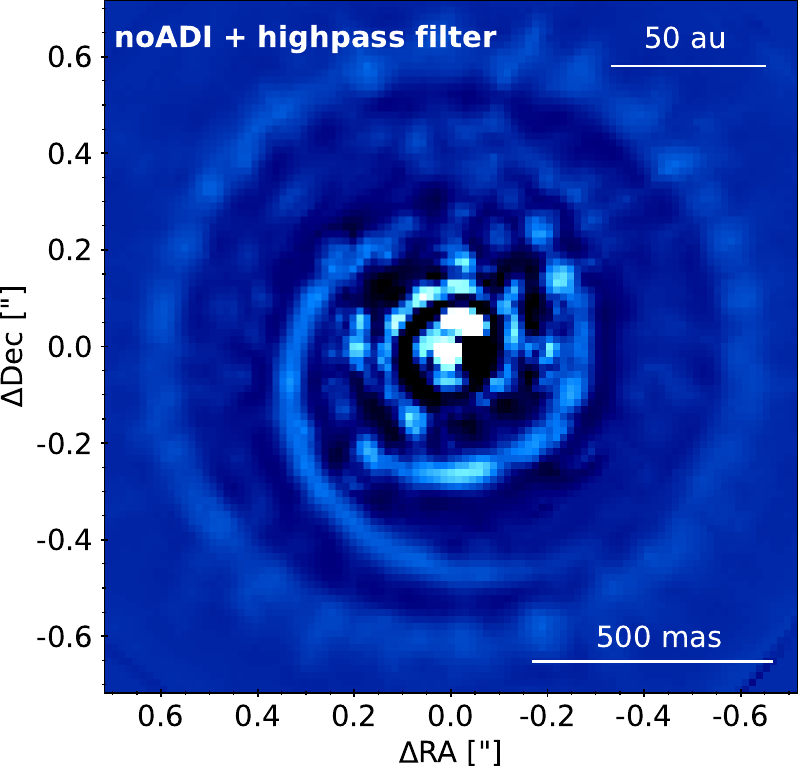}
    \end{subfigure}

    \vspace{0.2cm}

    \begin{subfigure}{0.35\textwidth}
        \centering
        \includegraphics[width=\linewidth]{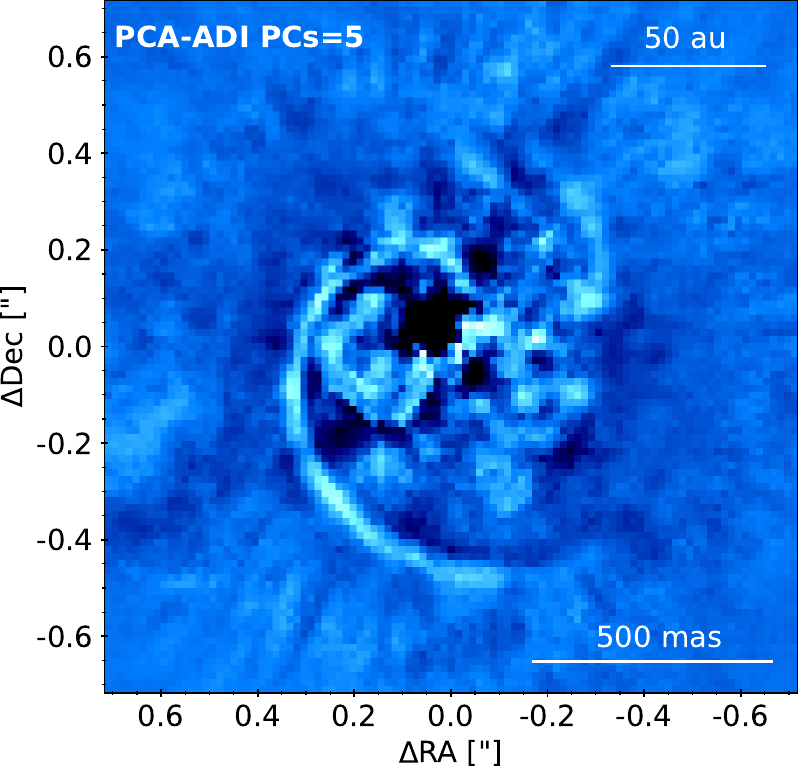}
    \end{subfigure}
    \begin{subfigure}{0.35\textwidth}
        \centering
        \includegraphics[width=\linewidth]{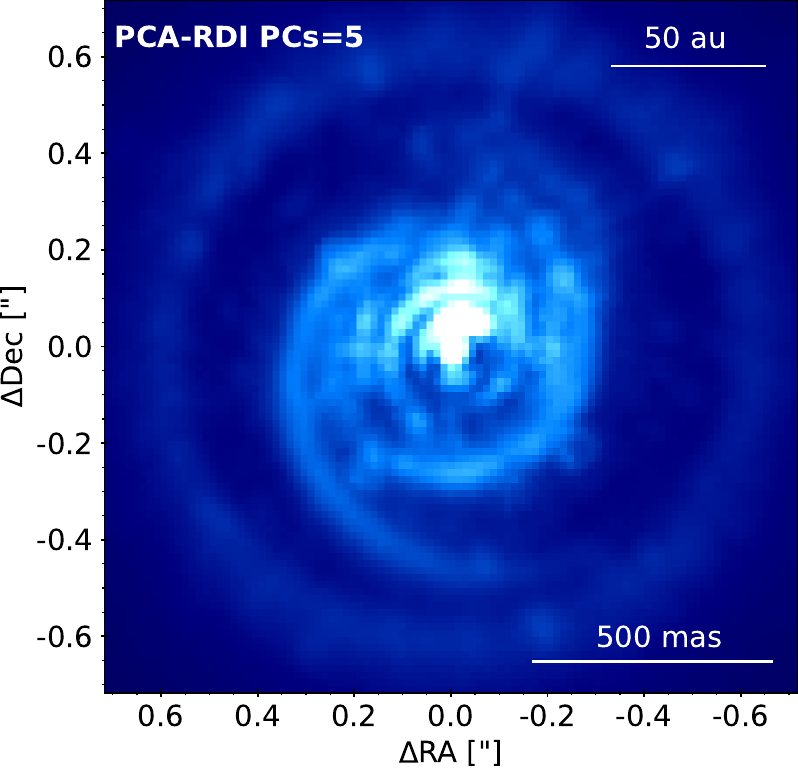}
    \end{subfigure}

    \vspace{0.2cm}

    \begin{subfigure}{0.35\textwidth}
        \centering
        \includegraphics[width=\linewidth]{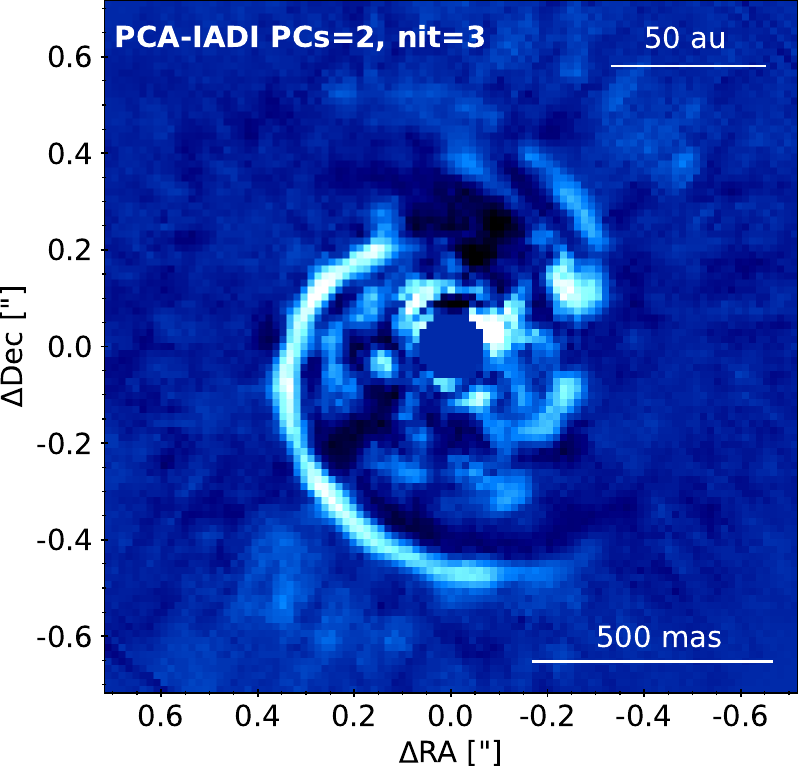}
    \end{subfigure}
    \begin{subfigure}{0.35\textwidth}
        \centering
        \includegraphics[width=\linewidth]{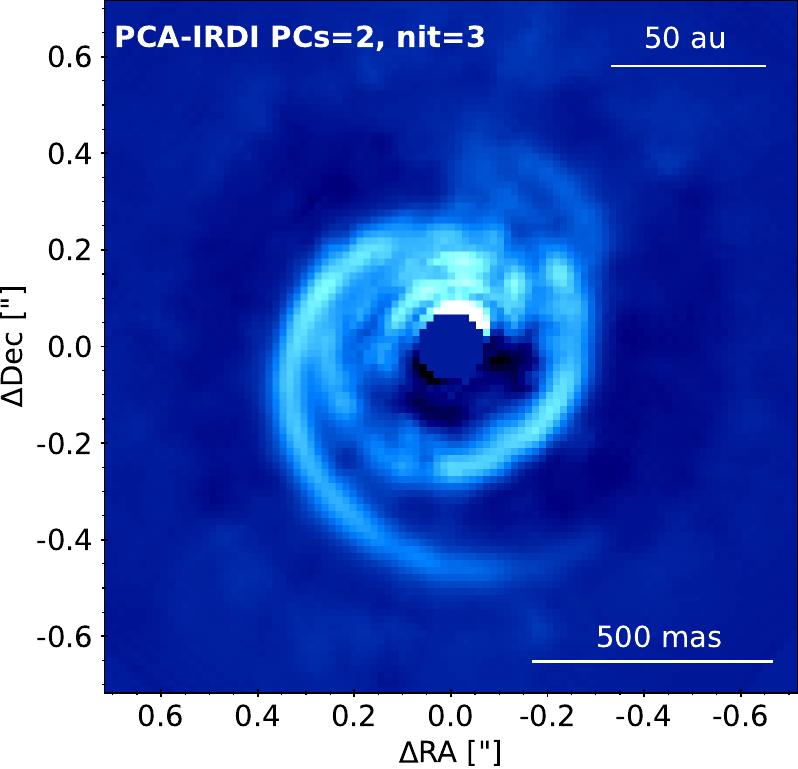}
    \end{subfigure}

    \caption{Final reduced images of SHARK-NIR obtained with different post-processing algorithms. The ring-like feature outside the coronagraphic mask, better observed in the noADI and the PCA-RDI images, is likely associated with the Airy diffraction pattern. The intensity scale is arbitrary to highlight disc features.}
    \label{fig:SN-reduced_others}
\end{figure}

\twocolumn

\end{appendix}
\end{document}